\documentclass[11pt]{article}
\usepackage[a4paper,margin=1in]{geometry}
\usepackage[T1]{fontenc}
\usepackage{lmodern}
\usepackage{microtype}
\usepackage{amsmath,amssymb}
\usepackage{dsfont}
\usepackage{graphicx}
\usepackage{booktabs}
\usepackage{caption}
\usepackage{xcolor}
\usepackage[numbers,sort&compress]{natbib}
\usepackage[bottom]{footmisc}
\usepackage[hidelinks]{hyperref}
\hypersetup{pdftitle={Perceived vs. self-reported gender and age from voice: a study on 886k consumer app recordings},
  pdfauthor={Mikalai Karaliou}}

\graphicspath{{figures/}}

\newcommand{\ciGoldModelGender}{0.976~[0.951;\,0.988]}
\newcommand{\knGoldModelGender}{283/290}
\newcommand{\ciGoldModelDisagree}{0.957~[0.896;\,0.983]}

\newcommand{\ciGoldModelOutside}{0.983~[0.960;\,0.993]}

\newcommand{\knGoldModelInZoneUnamb}{3/290}
\newcommand{\ciGoldAmbInZone}{0.200~[0.057;\,0.510]}

\newcommand{\ciGoldModelAge}{0.429~[0.372;\,0.488]}

\newcommand{\ciGoldModelAgeW}{0.895~[0.853;\,0.926]}

\newcommand{\ciGoldSurveyGender}{0.912~[0.867;\,0.942]}

\newcommand{\ciGoldSurveyAge}{0.382~[0.326;\,0.440]}

\newcommand{\ciGoldSurveyAgeW}{0.869~[0.824;\,0.904]}

\newcommand{\ciGoldDetectorDisagree}{0.181~[0.116;\,0.271]}

\newcommand{\ciGoldPitchDisagree}{0.553~[0.453;\,0.650]}

\newcommand{\ciGoldMajorityAge}{0.433~[0.375;\,0.492]}

\newcommand{\ciGoldMajorityAgeW}{0.898~[0.857;\,0.929]}

\newcommand{\ciGoldListenersSideSurvey}{0.819~[0.729;\,0.884]}

\newcommand{\ciGoldProbeLast}{0.945~[0.912;\,0.966]}

\newcommand{\ciGoldProbeLastAge}{0.371~[0.316;\,0.429]}

\newcommand{\ciGoldProbeLastAgeW}{0.844~[0.796;\,0.882]}

\newcommand{\ciGoldProbeSix}{0.972~[0.947;\,0.986]}

\newcommand{\ciGoldProbeSixAge}{0.364~[0.309;\,0.422]}

\newcommand{\ciGoldProbeSixAgeW}{0.844~[0.796;\,0.882]}

\newcommand{\ciGoldDetectorOther}{1.000~[0.926;\,1.000]}
\newcommand{\knGoldDetectorOther}{48/48}
\newcommand{\ciGoldModelPaired}{0.973~[0.943;\,0.988]}

\newcommand{\ciGoldModelPairedOther}{0.985~[0.946;\,0.996]}

\newcommand{\ciGoldSurveyOther}{0.977~[0.935;\,0.992]}

\newcommand{\ciLooOutside}{0.979~[0.955;\,0.990]}

\newcommand{\ciLooInZone}{0.007~[0.002;\,0.025]}
\newcommand{\knLooInZone}{2/290}
\newcommand{\ciGoldModelZoneAll}{0.017~[0.007;\,0.038]}
\newcommand{\knGoldModelZoneAll}{5/300}

\newcommand{\ciGoldSOneWavlmAge}{0.415~[0.358;\,0.474]}

\newcommand{\ciGoldSOneWhisperAge}{0.473~[0.415;\,0.532]}

\newcommand{\ciPairGenderOneTwo}{0.947~[0.915;\,0.967]}

\newcommand{\ciPairGenderOneThree}{0.957~[0.927;\,0.975]}

\newcommand{\ciPairGenderTwoThree}{0.983~[0.962;\,0.993]}

\newcommand{\ciPairAgeOneTwo}{0.602~[0.544;\,0.657]}

\newcommand{\ciPairAgeOneThree}{0.627~[0.569;\,0.681]}

\newcommand{\ciPairAgeTwoThree}{0.675~[0.619;\,0.726]}

\newcommand{\ciPairAgeWOneTwo}{0.975~[0.950;\,0.988]}

\newcommand{\ciPairAgeWOneThree}{0.965~[0.936;\,0.981]}

\newcommand{\ciPairAgeWTwoThree}{0.997~[0.980;\,0.999]}

\newcommand{\ciDisagreeAcc}{0.823~[0.789;\,0.853]}

\newcommand{\ciDisagreeAccUser}{0.937~[0.906;\,0.958]}

\newcommand{\ciDisagreeWithDetector}{0.177~[0.147;\,0.211]}

\newcommand{\ciTestTypeGenderAcc}{0.979~[0.964;\,0.987]}

\newcommand{\ciTestTypeAgeW}{0.972~[0.959;\,0.981]}

\newcommand{\ciLegacyEvalSelf}{0.352~[0.299;\,0.409]}

\newcommand{\ciLegacyEvalSelfW}{0.778~[0.726;\,0.823]}

\newcommand{\ciPitchShiftMonotone}{0.253~[0.207;\,0.305]}

\newcommand{\ciGoldModelAUC}{0.997~[0.990;\,1.000]}

\newcommand{\vVoxAgeListed}{1{,}127}
\newcommand{\vVoxAgeBelowEighteen}{9}
\newcommand{\vVoxAgeSpk}{1{,}118}
\newcommand{\vVoxAgeUtt}{8{,}561}
\newcommand{\vVoxGenderSpk}{1{,}678}
\newcommand{\vVoxGenderUtt}{33{,}529}
\newcommand{\vVoxGenderMaxPerSpk}{20}
\newcommand{\vVoxDurMedian}{5.8}
\newcommand{\vVoxAgeIntNewSpkExact}{0.577}
\newcommand{\vVoxAgeIntNewSpkWone}{0.962}
\newcommand{\vVoxAgeIntNewSpkMae}{0.46}

\newcommand{\vVoxAgeIntNewSpkPredB}{0.236}

\newcommand{\vVoxAgeIntNewSpkPredD}{0.335}
\newcommand{\vVoxAgeIntNewUttExact}{0.614}
\newcommand{\vVoxAgeIntNewUttWone}{0.965}

\newcommand{\vVoxAgeFpNewSpkExact}{0.578}
\newcommand{\vVoxAgeFpNewSpkWone}{0.963}
\newcommand{\vVoxAgeFpNewSpkMae}{0.46}

\newcommand{\vVoxAgeFpNewSpkPredB}{0.308}

\newcommand{\vVoxAgeFpNewUttExact}{0.597}
\newcommand{\vVoxAgeFpNewUttWone}{0.955}

\newcommand{\vVoxAgeIntOldSpkExact}{0.541}
\newcommand{\vVoxAgeIntOldSpkWone}{0.946}
\newcommand{\vVoxAgeIntOldSpkMae}{0.51}

\newcommand{\vVoxAgeIntOldSpkPredB}{0.106}

\newcommand{\vVoxAgeIntOldUttExact}{0.607}
\newcommand{\vVoxAgeIntOldUttWone}{0.957}

\newcommand{\vVoxAgeFpOldSpkExact}{0.549}
\newcommand{\vVoxAgeFpOldSpkWone}{0.957}
\newcommand{\vVoxAgeFpOldSpkMae}{0.49}

\newcommand{\vVoxAgeFpOldSpkPredB}{0.151}

\newcommand{\vVoxAgeFpOldUttExact}{0.605}
\newcommand{\vVoxAgeFpOldUttWone}{0.960}

\newcommand{\vVoxAgeTrueB}{0.310}

\newcommand{\vVoxAgeTrueD}{0.392}
\newcommand{\vVoxAgeTrueDf}{0.392}
\newcommand{\vVoxAgeIntOldSpkPredDf}{0.412}
\newcommand{\vVoxAgeIntNewSpkPredDf}{0.335}
\newcommand{\vVoxAgeIntFpAgree}{0.864}
\newcommand{\vVoxGenSpkAuc}{0.9998}
\newcommand{\vVoxGenSpkBacc}{0.995}
\newcommand{\vVoxGenSpkRecF}{0.992}
\newcommand{\vVoxGenSpkRecM}{0.998}
\newcommand{\vVoxGenSpkZone}{0.008}
\newcommand{\vVoxGenUttAuc}{0.9957}
\newcommand{\vVoxGenUttBacc}{0.987}
\newcommand{\vVoxGenUttRecF}{0.983}
\newcommand{\vVoxGenUttRecM}{0.992}
\newcommand{\vVoxGenUttZone}{0.013}
\newcommand{\vVoxGenSpkBaccCi}{[0.991;\,0.998]}
\newcommand{\vCvSpk}{9{,}945}
\newcommand{\vCvSampled}{10{,}000}
\newcommand{\vCvMaleShare}{0.79}
\newcommand{\vCvDurMedian}{4.0}
\newcommand{\vCvLowQuality}{0.289}

\newcommand{\vCvIntFpDeltaAuc}{$-$0.0004}
\newcommand{\vCvIntFpAgeAgree}{0.862}
\newcommand{\vCvTeens}{1{,}273}

\newcommand{\vCvTeensM}{1{,}023}

\newcommand{\vCvTeensRecM}{0.861}
\newcommand{\vCvTeensRecMCi}{[0.839;\,0.881]}
\newcommand{\vCvTeensRecF}{0.980}

\newcommand{\vCvAdultBaccMin}{0.97}
\newcommand{\vCvAdultBaccMax}{0.99}
\newcommand{\vCvDecadeTable}{teens & 1{,}273 & 570 (0.45) & 501 (0.39) & 175 (0.14) & 27 (0.02) \\
20s & 4{,}341 & 857 (0.20) & 1{,}984 (0.46) & 1{,}310 (0.30) & 190 (0.04) \\
30s & 2{,}078 & 53 (0.03) & 559 (0.27) & 1{,}072 (0.52) & 394 (0.19) \\
40s & 1{,}007 & 7 (0.01) & 83 (0.08) & 427 (0.42) & 490 (0.49) \\
50s & 623 & 2 (0.00) & 5 (0.01) & 139 (0.22) & 477 (0.77) \\
60s & 383 & 2 (0.01) & 4 (0.01) & 23 (0.06) & 354 (0.92) \\
70s & 155 & 0 (0.00) & 0 (0.00) & 9 (0.06) & 146 (0.94) \\
80s & 17 & 0 (0.00) & 1 (0.06) & 0 (0.00) & 16 (0.94) \\
90s & 2 & 0 (0.00) & 0 (0.00) & 0 (0.00) & 2 (1.00) \\
not given & 66 & 11 (0.17) & 17 (0.26) & 24 (0.36) & 14 (0.21) \\}
\newcommand{\vVoxProfileAgeAcc}{0.676}
\newcommand{\vVoxProfileAgeFone}{0.624}
\newcommand{\vVoxProfileSexAcc}{0.977}
\newcommand{\vVoxProfileSexFone}{0.971}
\newcommand{\vVoxProfileParamsM}{318}
\newcommand{\vOurParamsM}{94.8}
\newcommand{\vParamRatio}{3.4}
\newcommand{\vShiftOne}{$-$0.12}
\newcommand{\vShiftTwo}{$-$0.57}
\newcommand{\vShiftThree}{$-$0.50}
\newcommand{\vFitRec}{25{,}054}
\newcommand{\vFitUsers}{3{,}570}
\newcommand{\vFitTvBefore}{0.092}
\newcommand{\vFitTvAfter}{0.001}
\newcommand{\vWThreeRec}{3{,}297}
\newcommand{\vWThreeUsers}{951}
\newcommand{\vWThreeBeforeExact}{0.562}
\newcommand{\vWThreeBeforeWone}{0.956}

\newcommand{\vWThreeBeforeFortyFive}{0.414}

\newcommand{\vWThreeAfterExact}{0.574}
\newcommand{\vWThreeAfterWone}{0.963}

\newcommand{\vWThreeAfterFortyFive}{0.315}

\newcommand{\vWThreeSurveyFortyFive}{0.308}
\newcommand{\vWThreeSurveyTwentyFive}{0.197}
\newcommand{\vWThreeBeforeTwentyFive}{0.123}
\newcommand{\vWThreeAfterTwentyFive}{0.234}
\newcommand{\vWThreeBeforeGap}{$+$0.106}
\newcommand{\vWThreeAfterGap}{$+$0.007}

\newcommand{\vGoldListenersFortyFive}{0.196}
\newcommand{\vGoldN}{275}

\newcommand{\vLiveDays}{11}
\newcommand{\vLiveRec}{3{,}272}
\newcommand{\vLiveUsers}{908}
\newcommand{\vLiveFortyFive}{0.338}
\newcommand{\vLiveSurveyFortyFive}{0.346}
\newcommand{\vLiveGap}{$-$0.008 [$-$0.037;\,$+$0.024]}
\newcommand{\vLiveExact}{0.601}
\newcommand{\vLiveWone}{0.966}

\newcommand{\vLiveVoiceRec}{2{,}681}
\newcommand{\vLiveVoiceGap}{$+$0.006 [$-$0.025;\,$+$0.036]}

\newcommand{\vLiveOnbRec}{205}
\newcommand{\vLiveOnbGap}{$-$0.068 [$-$0.128;\,$-$0.010]}

\newcommand{\vLiveAgeTestRec}{201}
\newcommand{\vLiveAgeTestGap}{$-$0.100 [$-$0.178;\,$-$0.030]}

\newcommand{\vTfAllRec}{43{,}509}
\newcommand{\vTfAllUsers}{8{,}489}

\newcommand{\vTfEnRec}{31{,}275}

\newcommand{\vTfEnWone}{0.959}

\newcommand{\vTfEnBias}{$+$0.10}

\newcommand{\vTfRuRec}{2{,}722}

\newcommand{\vTfRuWone}{0.944}

\newcommand{\vTfRuBias}{$-$0.03}

\newcommand{\vProdLangRec}{13{,}083}

\newcommand{\vPlAllRec}{13{,}083}
\newcommand{\vPlAllUsers}{2{,}188}
\newcommand{\vPlAllGap}{$-$0.003 [$-$0.024;\,$+$0.019]}
\newcommand{\vPlAllWone}{0.967}
\newcommand{\vPlAllExact}{0.598}

\newcommand{\vPlEnRec}{8{,}361}
\newcommand{\vPlEnUsers}{1{,}480}
\newcommand{\vPlEnGap}{$+$0.012 [$-$0.014;\,$+$0.040]}
\newcommand{\vPlEnWone}{0.967}
\newcommand{\vPlEnExact}{0.597}

\newcommand{\vPlEnDur}{16.3}
\newcommand{\vPlRuRec}{1{,}688}
\newcommand{\vPlRuUsers}{315}
\newcommand{\vPlRuGap}{$-$0.107 [$-$0.164;\,$-$0.054]}
\newcommand{\vPlRuWone}{0.961}
\newcommand{\vPlRuExact}{0.557}

\newcommand{\vPlRuDur}{16.1}
\newcommand{\vPlEsRec}{1{,}028}
\newcommand{\vPlEsUsers}{188}
\newcommand{\vPlEsGap}{$+$0.014 [$-$0.040;\,$+$0.071]}
\newcommand{\vPlEsWone}{0.978}
\newcommand{\vPlEsExact}{0.623}

\newcommand{\vPlEsDur}{16.3}
\newcommand{\vPlFrRec}{444}
\newcommand{\vPlFrUsers}{76}
\newcommand{\vPlFrGap}{$+$0.016 [$-$0.092;\,$+$0.135]}
\newcommand{\vPlFrWone}{0.977}
\newcommand{\vPlFrExact}{0.633}

\newcommand{\vPlFrDur}{17.4}
\newcommand{\vPlUkRec}{296}
\newcommand{\vPlUkUsers}{59}
\newcommand{\vPlUkGap}{$-$0.135 [$-$0.243;\,$-$0.026]}
\newcommand{\vPlUkWone}{0.973}
\newcommand{\vPlUkExact}{0.639}

\newcommand{\vPlUkDur}{15.9}
\newcommand{\vPlItRec}{264}
\newcommand{\vPlItUsers}{51}
\newcommand{\vPlItGap}{$+$0.186 [$+$0.045;\,$+$0.317]}
\newcommand{\vPlItWone}{0.966}
\newcommand{\vPlItExact}{0.557}

\newcommand{\vPlItDur}{15.3}
\newcommand{\vPlDeRec}{217}
\newcommand{\vPlDeUsers}{48}
\newcommand{\vPlDeGap}{$-$0.032 [$-$0.173;\,$+$0.093]}
\newcommand{\vPlDeWone}{0.954}
\newcommand{\vPlDeExact}{0.774}

\newcommand{\vPlDeDur}{16.3}
\newcommand{\vPlMsRec}{216}
\newcommand{\vPlMsUsers}{73}
\newcommand{\vPlMsGap}{$+$0.037 [$-$0.076;\,$+$0.142]}
\newcommand{\vPlMsWone}{0.949}
\newcommand{\vPlMsExact}{0.639}

\newcommand{\vPlMsDur}{15.5}
\newcommand{\vPlOtherRec}{569}
\newcommand{\vPlOtherUsers}{220}
\newcommand{\vPlOtherGap}{$+$0.019 [$-$0.044;\,$+$0.078]}
\newcommand{\vPlOtherWone}{0.960}
\newcommand{\vPlOtherExact}{0.580}

\newcommand{\vPlOtherDur}{16.8}
\newcommand{\vPlDurMin}{15}
\newcommand{\vPlDurMax}{17}
\newcommand{\vSampleUsers}{2{,}000}
\newcommand{\vSampleRuShare}{0.16}

\newcommand{\vTfRuUserShare}{0.08}
\newcommand{\vParityRec}{2{,}300}
\newcommand{\vParityAgree}{0.88}
\newcommand{\vParityAgreeShift}{0.87}
\newcommand{\vParityIntFortyFiveShift}{594}
\newcommand{\vParityFpFortyFiveShift}{508}
\newcommand{\vParityIntFortyFive}{745}
\newcommand{\vParityFpFortyFive}{660}
\newcommand{\vVoxUttPerSpkMedian}{4}
\newcommand{\vVoxUttPerSpkMax}{123}
\newcommand{\vVoxConstUttExact}{0.254}
\newcommand{\vVoxConstUttWone}{0.960}
\newcommand{\vVoxIntNewUttQwk}{0.672}
\newcommand{\vVoxIntOldUttQwk}{0.634}
\newcommand{\vVoxFpNewUttQwk}{0.669}
\newcommand{\vVoxFpOldUttQwk}{0.660}
\newcommand{\vVoxConstSpkExact}{0.229}
\newcommand{\vVoxConstSpkWone}{0.931}
\newcommand{\vVoxIntNewSpkQwk}{0.686}
\newcommand{\vVoxIntOldSpkQwk}{0.633}
\newcommand{\vVoxFpNewSpkQwk}{0.709}
\newcommand{\vVoxFpOldSpkQwk}{0.673}
\newcommand{\vVoxSpkExactBig}{0.608}
\newcommand{\vVoxSpkExactSmall}{0.536}
\newcommand{\vVoxSpkMeanUttExact}{0.552}
\newcommand{\vCvAdultN}{8{,}606}
\newcommand{\vCvAdultAuc}{0.991}
\newcommand{\vCvAdultAucCi}{[0.988;\,0.994]}
\newcommand{\vCvAdultBal}{0.978}
\newcommand{\vCvAdultBalCi}{[0.974;\,0.982]}
\newcommand{\vCvAdultRecallF}{0.969}
\newcommand{\vCvAdultRecallM}{0.986}
\newcommand{\vCvAdultZone}{0.005}
\newcommand{\vCvTeenN}{1{,}273}
\newcommand{\vCvTeenAuc}{0.963}
\newcommand{\vCvTeenAucCi}{[0.949;\,0.973]}
\newcommand{\vCvTeenBal}{0.921}
\newcommand{\vCvTeenBalCi}{[0.907;\,0.933]}
\newcommand{\vCvTeenRecallF}{0.980}
\newcommand{\vCvTeenRecallM}{0.861}
\newcommand{\vCvTeenZone}{0.024}
\newcommand{\vCvNoAge}{66}

\newcommand{\vLidCvClips}{9{,}648}

\newcommand{\vLidCvEn}{0.960}
\newcommand{\vTeightRecQwk}{0.757}
\newcommand{\vTeightUserQwk}{0.810}
\newcommand{\vTeightLegacyQwk}{0.318}
\newcommand{\vTeightGoldModelQwk}{0.496}
\newcommand{\vTeightGoldSurveyQwk}{0.421}
\newcommand{\vGoldSurveyExact}{0.382}
\newcommand{\vGoldSurveyWone}{0.869}
\newcommand{\vGoldSurveyFortyFive}{0.273}
\newcommand{\vListenerPairsQwkMin}{0.721}
\newcommand{\vListenerPairsQwkMax}{0.783}
\newcommand{\vConstRandomExact}{0.398}
\newcommand{\vConstRandomWone}{0.903}
\newcommand{\vConstRandomN}{93}
\newcommand{\vGoldMeanSurvey}{1.66}
\newcommand{\vGoldMiddleSurvey}{0.55}
\newcommand{\vGoldCountSurveyA}{50}
\newcommand{\vGoldCountSurveytop}{75}
\newcommand{\vGoldMeanListeners}{1.72}
\newcommand{\vGoldMiddleListeners}{0.70}
\newcommand{\vGoldCountListenersA}{28}
\newcommand{\vGoldCountListenerstop}{54}
\newcommand{\vGoldMeanModel}{1.84}
\newcommand{\vGoldMiddleModel}{0.52}

\newcommand{\vGoldCountModeltop}{90}
\newcommand{\vListenTwoOne}{14}
\newcommand{\vListenAuthorOdd}{11}
\newcommand{\vListenAuthorP}{0.001}
\newcommand{\vListenNoAuthor}{295}
\newcommand{\vListenN}{300}
\newcommand{\vEsEightOldQwk}{0.740}
\newcommand{\vEsEightOldExact}{0.572}
\newcommand{\vEsEightOldWone}{0.949}

\newcommand{\vEsEightOldFortyFive}{0.333}
\newcommand{\vEsEightOldTwentyFive}{0.152}
\newcommand{\vEsEightOldTv}{0.104}
\newcommand{\vEsEightNewQwk}{0.755}
\newcommand{\vEsEightNewExact}{0.592}
\newcommand{\vEsEightNewWone}{0.960}

\newcommand{\vEsEightNewN}{43{,}447}
\newcommand{\vEsEightNewFortyFive}{0.264}
\newcommand{\vEsEightNewTwentyFive}{0.246}
\newcommand{\vEsEightNewTv}{0.027}
\newcommand{\vEsEightDeltaExact}{$+$0.020 [$+$0.015;\,$+$0.025]}
\newcommand{\vEsEightDeltaWone}{$+$0.011 [$+$0.010;\,$+$0.013]}

\newcommand{\vEsEightRecords}{43{,}509}

\newcommand{\vEsEightAuc}{0.992}
\newcommand{\vEsEightSurveyFortyFive}{0.257}
\newcommand{\vEsEightSurveyTwentyFive}{0.229}
\newcommand{\vEsFpSameFortyFive}{0.287}
\newcommand{\vQuantShareOfExcess}{0.61}
\newcommand{\vGoldEightOldQwk}{0.474}
\newcommand{\vGoldEightOldExact}{0.425}
\newcommand{\vGoldEightOldWone}{0.887}

\newcommand{\vGoldEightOldFortyFive}{0.345}

\newcommand{\vGoldEightOldTv}{0.171}
\newcommand{\vGoldEightNewQwk}{0.505}
\newcommand{\vGoldEightNewExact}{0.451}
\newcommand{\vGoldEightNewWone}{0.909}

\newcommand{\vGoldEightNewN}{275}
\newcommand{\vGoldEightNewFortyFive}{0.295}

\newcommand{\vGoldEightNewTv}{0.124}
\newcommand{\vGoldEightDeltaExact}{$+$0.025 [$-$0.015;\,$+$0.065]}
\newcommand{\vGoldEightDeltaWone}{$+$0.022 [$+$0.007;\,$+$0.040]}

\newcommand{\vGoldEightAgeSurveyK}{105}

\newcommand{\vGoldEightGenderPairedN}{226}
\newcommand{\vGoldEightGenderModel}{0.969}
\newcommand{\vGoldEightGenderSurvey}{0.912}
\newcommand{\vGoldEightGenderP}{0.004}
\newcommand{\vGoldEightGenderWModel}{0.984}
\newcommand{\vGoldEightGenderWSurvey}{0.974}
\newcommand{\vGoldEightGDisN}{94}
\newcommand{\vGoldEightGDisModel}{0.947}
\newcommand{\vGoldEightGDisModelCi}{[0.881;\,0.977]}
\newcommand{\vGoldEightGDisOnlyModel}{15}
\newcommand{\vGoldEightGDisOnlySurvey}{3}
\newcommand{\vGoldEightGDisP}{0.008}
\newcommand{\vGoldEightGOthN}{132}
\newcommand{\vGoldEightGOthModel}{0.985}
\newcommand{\vGoldEightGOthModelCi}{[0.946;\,0.996]}
\newcommand{\vGoldEightGOthOnlyModel}{1}
\newcommand{\vGoldEightGOthOnlySurvey}{0}
\newcommand{\vGoldEightGOthP}{1.000}
\newcommand{\vGoldEightGAllN}{226}
\newcommand{\vGoldEightGAllModel}{0.969}
\newcommand{\vGoldEightGAllModelCi}{[0.937;\,0.985]}
\newcommand{\vGoldEightGAllOnlyModel}{16}
\newcommand{\vGoldEightGAllOnlySurvey}{3}
\newcommand{\vGoldEightGAllP}{0.004}
\newcommand{\vGoldEightGWModelCi}{[0.945;\,0.996]}
\newcommand{\vGoldEightGWSurveyCi}{[0.932;\,0.990]}
\newcommand{\vEsFpAuc}{0.9923}
\newcommand{\vEsEightAucFour}{0.9922}
\newcommand{\vEsAucDelta}{$-$0.00005}
\newcommand{\vEsGenderN}{30{,}454}
\newcommand{\vEsGenderAgree}{0.996}
\newcommand{\vEsGenderAgreeN}{43{,}509}

\newcommand{\vEsFpSameExactFour}{0.5895}
\newcommand{\vEsFpSameWoneFour}{0.9548}
\newcommand{\vEsEightOldExactFour}{0.5721}
\newcommand{\vEsEightOldWoneFour}{0.9488}
\newcommand{\vEsFpAucFive}{0.99229}
\newcommand{\vEsEightAucFive}{0.99224}
\newcommand{\vEsQuantDeltaExact}{$-$0.017}
\newcommand{\vEsQuantDeltaWone}{$-$0.006}

\newcommand{\vGFourFpOldExact}{0.429}
\newcommand{\vGFourFpOldQwk}{0.496}
\newcommand{\vGFourFpOldWone}{0.895}
\newcommand{\vGFourFpOldK}{118}
\newcommand{\vGFourFpOldP}{0.193}
\newcommand{\vGFourIntOldExact}{0.425}
\newcommand{\vGFourIntOldQwk}{0.474}
\newcommand{\vGFourIntOldWone}{0.887}
\newcommand{\vGFourIntOldK}{117}
\newcommand{\vGFourIntOldP}{0.246}
\newcommand{\vGFourFpNewExact}{0.415}
\newcommand{\vGFourFpNewQwk}{0.484}
\newcommand{\vGFourFpNewWone}{0.905}
\newcommand{\vGFourFpNewK}{114}
\newcommand{\vGFourFpNewP}{0.368}
\newcommand{\vGFourIntNewExact}{0.451}
\newcommand{\vGFourIntNewQwk}{0.505}
\newcommand{\vGFourIntNewWone}{0.909}
\newcommand{\vGFourIntNewK}{124}
\newcommand{\vGFourIntNewP}{0.045}

\newcommand{\vGoldAgePairedExactP}{0.193}
\newcommand{\vGoldAgePairedWoneP}{0.296}

\newcommand{\vParityDisagree}{0.12}

\newcommand{\vConstWThreeExact}{0.433}
\newcommand{\vConstWThreeWone}{0.938}
\newcommand{\vConstLiveExact}{0.406}
\newcommand{\vConstLiveWone}{0.950}
\newcommand{\vConstEsEightExact}{0.318}
\newcommand{\vConstEsEightWone}{0.805}
\newcommand{\vConstGoldExact}{0.433}
\newcommand{\vConstGoldWone}{0.898}
\newcommand{\vConstVoxExact}{0.229}
\newcommand{\vConstVoxWone}{0.931}
\newcommand{\vWThreeBeforeQwk}{0.607}
\newcommand{\vWThreeBeforeTv}{0.106}
\newcommand{\vWThreeAfterQwk}{0.631}
\newcommand{\vWThreeAfterTv}{0.044}
\newcommand{\vLiveQwk}{0.662}
\newcommand{\vLiveTv}{0.031}
\newcommand{\vLivePredA}{0.055}
\newcommand{\vLiveSurveyA}{0.050}
\newcommand{\vLivePredB}{0.223}
\newcommand{\vLiveSurveyB}{0.197}
\newcommand{\vLivePredC}{0.383}
\newcommand{\vLiveSurveyC}{0.406}
\newcommand{\vLivePredtop}{0.338}
\newcommand{\vLiveSurveytop}{0.346}
\newcommand{\vAgeTestWThreeSurveyFortyFive}{0.315}
\newcommand{\vAgeTestLiveSurveyFortyFive}{0.413}
\newcommand{\vAgeTestLiveModelFortyFive}{0.313}
\newcommand{\vPlAllRecallFortyFive}{0.726}
\newcommand{\vPlAllSurveyFortyFive}{0.398}
\newcommand{\vPlEnRecallFortyFive}{0.742}
\newcommand{\vPlEnSurveyFortyFive}{0.390}
\newcommand{\vPlRuRecallFortyFive}{0.562}
\newcommand{\vPlRuSurveyFortyFive}{0.389}
\newcommand{\vPlEsRecallFortyFive}{0.797}
\newcommand{\vPlEsSurveyFortyFive}{0.384}
\newcommand{\vPlFrRecallFortyFive}{0.789}
\newcommand{\vPlFrSurveyFortyFive}{0.514}
\newcommand{\vPlUkRecallFortyFive}{0.624}
\newcommand{\vPlUkSurveyFortyFive}{0.503}
\newcommand{\vPlItRecallFortyFive}{0.808}
\newcommand{\vPlItSurveyFortyFive}{0.295}
\newcommand{\vPlDeRecallFortyFive}{0.820}
\newcommand{\vPlDeSurveyFortyFive}{0.512}
\newcommand{\vPlMsRecallFortyFive}{0.815}
\newcommand{\vPlMsSurveyFortyFive}{0.551}
\newcommand{\vPlOtherRecallFortyFive}{0.733}
\newcommand{\vPlOtherSurveyFortyFive}{0.369}
\newcommand{\vPlUsersSum}{2{,}510}
\newcommand{\vCvIncompatible}{0.296}
\newcommand{\vCvOlder}{0.263}
\newcommand{\vCvYounger}{0.033}
\newcommand{\vBucketA}{18--24}
\newcommand{\vBucketB}{25--34}
\newcommand{\vBucketC}{35--44}
\newcommand{\vBucketD}{45+}

\newcommand{\pmale}{$p_{\text{male}}$}
\newcommand{\taum}{\tau_{m}}
\newcommand{\tauf}{\tau_{f}}

\title{Perceived vs.\ self-reported gender and age from voice:\\
a study on 886k consumer app recordings}
\author{Mikalai Karaliou\\
Vocal Image O\"U, Tallinn, Estonia\\
\texttt{nickk@vocalimage.com}}
\date{December 2026 (version 2)}

\begin{document}
\maketitle

\begin{abstract}
A consumer voice-training app wants to tell users how their voice \emph{sounds}, but at scale it
has only self-reported gender and age, which describe the person rather than the voice. We study
the gap between the two on 886k recordings of 170k app users. %
A blind perceptual gold set of 300 recordings rated by three listeners (Fleiss $\kappa = 0.929$
for gender, Krippendorff $\alpha = 0.723$ for age) is the reference for perceived
gender. %
An end-to-end WavLM-Base+ model is trained on self-report and calibrated with an explicit
\emph{ambiguous} zone; numbers below are for its production version (int8 encoder,
v1.0.1). Against self-report it reaches a gender ROC-AUC of \vEsEightAuc{} and, for
age in four buckets, an exact accuracy of \vEsEightNewExact{} (QWK \vEsEightNewQwk).
The gold set is enriched with recordings where self-report and a third-party detector
disagree. On the \vGoldEightGenderPairedN{} unambiguous gold voices
with a self-reported gender the model agrees with the listeners on \vGoldEightGenderModel{} and
self-report on \vGoldEightGenderSurvey{} (McNemar $p = \vGoldEightGenderP$); the gap lies in the
enriched quota, and weighted to the population the estimates are
\vGoldEightGenderWModel{} and \vGoldEightGenderWSurvey. On age against the listeners the
model reaches a QWK of \vGoldEightNewQwk{} on 275 recordings and self-report
\vTeightGoldSurveyQwk. %
In production one 2-vCPU task serves 0.33 recordings per second; %
over three weeks, in shadow mode and then live, it answered 0.987 of 59{,}724 recordings at a
median latency of 3.6\,s. %
On public corpora it reaches a gender balanced accuracy of \vVoxGenUttBacc{} per
utterance on VoxCeleb Enriched and \vCvAdultBal{} on adult speakers of Common Voice 28.0
(\vCvTeenBal{} on teens), and an age exact accuracy of \vVoxAgeIntNewSpkExact{} on VoxCeleb
(QWK \vVoxIntNewSpkQwk). A threshold shift fitted on production traffic closed the 45+ gap for
new users over \vLiveDays{} days live; Russian speech is heard younger than reported. %
We report the protocol, the failure modes and the ethical framing; data, code and model are not
released.
\end{abstract}

\section{Introduction}\label{sec:intro}

A consumer voice-training app helps people change how their voice comes across: deeper or
lighter, more confident, younger or older-sounding, more masculine or more feminine. A natural
feedback signal is a judgement of the voice as a stranger would hear it, such as ``your voice is
perceived as female'' or ``your voice sounds 25--34''. This is a property of the recording, not
of the speaker: it can change from one exercise to the next, and it can differ from the gender and
age the speaker reports.

At scale such an app has only self-reported labels: gender and an age bucket from a profile
survey. Before this work the app we study obtained a voice-gender answer from a third-party
commercial gender detector; that detector agrees with self-reported gender on 0.921 of the
recordings it answered. %
The remaining recordings are exactly the cases the feature exists for, and the question is
whether self-report or the detector is closer to what a listener hears. On a blind gold set the
answer is clear: where the two disagree, listeners side with self-report on \ciGoldListenersSideSurvey{}
of the 94 unambiguous voices of that quota. %

This report makes five contributions.
\begin{enumerate}
\item A description of 886k recordings from 170k users of a voice-training app with
self-reported gender and age, and of the third-party signals attached to them
(Section~\ref{sec:data}).
\item A blind perceptual gold set of 300 recordings with three listeners, its protocol, its
agreement, and how self-report compares with perception (Section~\ref{sec:gold}).
\item A two-stage recipe---frozen large encoders to choose the set-up, then an end-to-end
\mbox{WavLM-Base+} model with an ordinal (CORAL) age head, temperature scaling, a label-prior
correction and a perceptually tuned ambiguous zone---compared with six baselines
(Sections~\ref{sec:baselines}--\ref{sec:results}).
\item A CPU deployment, its integration in the app (first in shadow mode, then live) and its
measured throughput, latency and production traffic (Sections~\ref{sec:results} and~\ref{sec:deploy}).
\item New in this version: a validation on two public corpora, a threshold shift fitted on
production traffic and validated on \vLiveDays{} days of live use, and the error by spoken language
(Section~\ref{sec:validation}).
\end{enumerate}

\subsection{Related work}

\paragraph{Self-supervised speech encoders.} WavLM~\cite{chen2022wavlm} is pre-trained with
masked speech denoising and prediction and leads the SUPERB benchmark~\cite{yang2021superb} on
speaker-related tasks; Whisper~\cite{radford2023whisper} is a weakly supervised encoder--decoder
for recognition whose encoder is also a strong general feature extractor. We use both frozen in
the first stage and fine-tune WavLM-Base+ in the second.

\paragraph{Age and gender from speech.} Benchmarks for automatic age and gender recognition use
read or broadcast speech with self-reported or curated metadata: Common
Voice~\cite{ardila2020commonvoice} carries optional self-reported age and gender, VoxCeleb was
enriched with age and gender labels in~\cite{hechmi2021voxceleb}, and TIMIT is a standard set for
age and height estimation~\cite{kalluri2020profiling}. Transformer-based predictors trained on
such corpora report strong gender accuracy and much weaker age
estimates~\cite{burkhardt2023agegender}, and Vox-Profile~\cite{feng2025voxprofile} benchmarks speech
foundation models on age, sex and other speaker traits over TIMIT, VoxCeleb and Common Voice. All
of them treat the metadata as the truth; none
measures how listeners perceive the same recordings.

\paragraph{Perception of gender and age.} Listeners rely on $f_0$ and formant frequencies to
tell male from female voices~\cite{hillenbrand2009f0}, and articulation and prosody also
contribute~\cite{leung2018gender}. Perceived age is far noisier: speech rate and $f_0$ are
among its cues~\cite{harnsberger2008perceivedage}, and estimates vary with speech
style~\cite{skoogwaller2015age}. We measure listener agreement with Fleiss'
$\kappa$~\cite{fleiss1971} and Krippendorff's ordinal $\alpha$~\cite{hayes2007krippendorff}.

\paragraph{Ordinal heads, calibration, label shift.} CORAL~\cite{cao2020coral} gives a
rank-consistent ordinal head for age. Temperature scaling~\cite{guo2017calibration} is the
standard post-hoc calibration. Training with a re-balancing sampler changes the label prior; the
classic correction re-weights posteriors by the ratio of priors~\cite{saerens2002adjusting},
and label shift between training and deployment is analysed in~\cite{lipton2018labelshift}.

\paragraph{Ethics of automatic gender recognition.} Automatic gender recognition has been
criticised for encoding a binary, physiological model of gender and for misgendering, especially
of trans people~\cite{keyes2018misgendering,hamidi2018gender}. We return to these concerns in
Section~\ref{sec:limits}.

\section{Data}\label{sec:data}

\paragraph{Source.} The app stores every exercise and voice-test recording (mp3 from a phone
microphone, 6--60\,s) together with the user's profile survey. %
In 2026 (1 January to 16 November) it holds 6{,}271{,}850 recordings of 291{,}788 users, 21.5
recordings per user on average. %
All numbers in this report come from internal project reports, which are not published.
Recordings were made by users of a consumer voice-training app and are processed under the app's
Terms of Service and Privacy Policy, which permit their use for improving the service and its
speech-analysis models. Only internal aggregate results are reported; no recording, transcript,
or user-level information is released.
Two third-party signals appear in this report, both only as baselines: \emph{a third-party
commercial gender detector}, which scored part of the recordings (in the voice test only until
March 2026; ``the detector'' below), and \emph{a legacy age-estimation API (discontinued)}, which
scored the old age test until April 2026. From April 2026 until the launch of our model the
app's age answer came from another third-party service, which is not evaluated here.

\paragraph{Labels.} Self-reported gender takes four values (female, male, prefer not to say, a
legacy code) or is empty; self-reported age is one of six buckets (18--24, 25--34, 35--44, 45--54,
55--64, 65+). We merge the three oldest buckets into 45+: users of 55 and older are 5{,}460 of
the 206{,}801 users of 2026 with a survey age, 0.026. %
Female and male are the gender classes; ``prefer not to say'' is kept only to evaluate the
ambiguous zone. By the terms of service there are no users under 18.

\paragraph{Export.} We keep recordings of at least 3\,s that the user did not delete, exclude
role-play results (the file may contain more than the user's voice), and require at least one
label; at most 8 recordings per user are kept, chosen at random with a fixed seed.
Table~\ref{tab:funnel} gives the funnel. %
Identifiers are replaced with salted hashes. The recording type matters for coverage:
\emph{exercise} recordings (299{,}222), \emph{voice tests} (17{,}410) and \emph{other} practice
modes (569{,}460). %

\begin{table}[t]
\centering\small
\caption{From all 2026 recordings to the training set.}
\label{tab:funnel}
\begin{tabular}{lrr}
\toprule
 & recordings & users \\
\midrule
all app recordings, 2026-01-01 -- 2026-11-16 & 6{,}271{,}850 & 291{,}788 \\ %
deleted by the user (removed) & 61{,}722 & 2{,}395 \\ %
after the filters, before the cap & 5{,}239{,}904 & 170{,}469 \\ %
removed by the cap of 8 per user & 4{,}353{,}812 & 72{,}102 \\ %
\textbf{exported} & \textbf{886{,}092} & \textbf{170{,}469} \\ %
\quad with a gender label (female 272{,}778, male 341{,}090) & 613{,}868 & 123{,}269 \\ %
\quad with an age label & 885{,}307 & 170{,}344 \\ %
\quad with both & 613{,}091 & 123{,}145 \\ %
\quad gender ``prefer not to say'' (evaluation only) & 4{,}826 & 1{,}105 \\ %
\midrule
age label 18--24 / 25--34 / 35--44 / 45+ & \multicolumn{2}{r}{175{,}952 / 195{,}555 / 277{,}924 / 235{,}876} \\ %
\bottomrule
\end{tabular}
\end{table}

\begin{figure}[t]
\centering
\includegraphics[width=\linewidth]{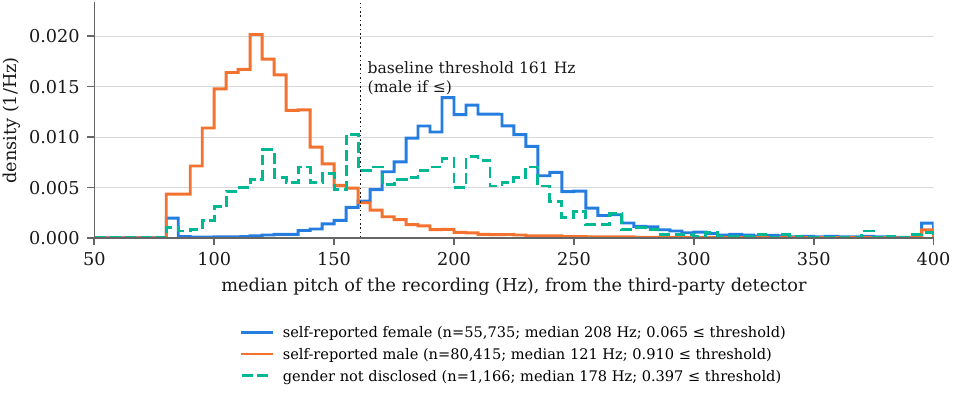}
\caption{Median pitch reported by the third-party gender detector, by self-reported gender, on
the 137{,}316 exported recordings with a valid detector answer whose survey gender is female, male
or ``prefer not to say''.
The dotted line is the pitch baseline of Section~\ref{sec:baselines} (fitted on the training
fold). Values outside 50--400\,Hz are counted in the edge bins.}
\label{fig:pitch}
\end{figure}

\paragraph{Third-party signals.} The detector returned a male and a female score and a median
pitch. Its output is valid for 218{,}773 exported recordings; another 23{,}666 carry a failed
analysis (pitch 0 and an arbitrary score, AUC 0.489 against self-report) and are treated as
unanswered. %
Coverage is 0.704 of exercises, 0.463 of voice tests and none of the other
modes; %
in the voice test the app stopped requesting a gender answer at the end of March 2026, so
voice-test recordings with a detector answer end there. %
Figure~\ref{fig:pitch} shows the detector's pitch by self-reported gender: 0.910 of
self-reported male and 0.065 of self-reported female recordings fall at or below 161\,Hz.
The legacy age-estimation API covers 6{,}427 exported recordings, all from January to April
2026. %

\paragraph{Splits.} Users are split 90/5/5 by a hash of the user id, so no voice appears in two
folds (Table~\ref{tab:splits}). Three evaluation sets come from the test fold:
\texttt{eval\_self}, every test recording with self-report as the label;
\texttt{eval\_disagree}, test recordings where self-reported gender and the detector disagree
($|p_{\text{det}} - \mathds{1}[\text{male}]| > 0.5$); and the gold set
(Section~\ref{sec:gold}). Metrics are computed per recording and per user (predictions averaged
over a user's recordings).

\begin{table}[t]
\centering\footnotesize
\caption{Folds and evaluation sets: recordings and users by fold, and the recordings with a
gender label, an age label and a valid detector answer. \texttt{eval\_disagree}: test
recordings where self-reported gender and the detector disagree. The counts are those of the
split, before the audio was fetched: Table~\ref{tab:gender} has 543 recordings of 347 users in
\texttt{eval\_disagree} because three files were missing or shorter than 3\,s after trimming
when the audio was fetched, and two users had no other recording in the set.
$^{*}$Test recordings with a gender label and a valid detector answer.}
\label{tab:splits}
\begin{tabular}{lrrrrr}
\toprule
fold & recordings & users & with gender & with age & detector answer \\
\midrule
train & 797{,}152 & 153{,}359 & 551{,}816 & 796{,}473 & 196{,}585 \\ %
val & 44{,}553 & 8{,}556 & 30{,}945 & 44{,}511 & 11{,}073 \\ %
test & 44{,}387 & 8{,}554 & 31{,}107 & 44{,}323 & 11{,}115 \\ %
\midrule
\texttt{eval\_disagree} (test) & 546 & 349 & & & \\ %
detector comparison set$^{*}$ & 6{,}913 & 2{,}602 & & & \\ %
\bottomrule
\end{tabular}
\end{table}

\paragraph{Audio.} Recordings are decoded to 16\,kHz mono, leading and trailing silence is
trimmed at $-40$\,dBFS, and the first 15\,s are kept. Of the 886{,}092 exported recordings,
886{,}086 were fetched: the other six are training-fold recordings whose only survey answer is
``prefer not to say'', which is not a training label. %
Of the fetched recordings 0.9988
decoded; 1{,}051 files no longer existed; 869{,}276 pass the quality gate (speech, at least 3\,s
after trimming, SNR at least 5\,dB). The median duration is 11.5\,s. %
On the stage-1 subset, 0.337 of recordings are longer than 15\,s after trimming and 0.0072 have an
SNR below 5\,dB. %

\paragraph{Public corpora.} Section~\ref{sec:public} evaluates the model on two public corpora,
without training or calibrating on them. The first is VoxCeleb2~\cite{chung2018voxceleb2}:
interviews of public figures from online video, licensed CC BY 4.0. We use it with the age and
gender labels and the test lists of VoxCeleb Enriched~\cite{hechmi2021voxceleb}, which are under
the MIT licence. The second is the English part of Common Voice
28.0~\cite{ardila2020commonvoice}: read sentences, released under CC0. Common Voice is obtained
from the Mozilla Data Collective: the dataset page restricts its use (no voice
cloning)~\cite{mdc2026cv28}, and the platform's terms forbid attempts to identify the speakers
(Terms, \S2(b)(viii))~\cite{mdc2026terms}. Both corpora are used for evaluation only. We report
aggregates. The ancillary files hold the VoxCeleb clip lists (public identifiers only) and the
selection script; the Common Voice list is not included, the script redraws it from the corpus and
checks it against the SHA-256 given there (Sections~\ref{sec:public} and~\ref{sec:limits}).

\section{Perceptual gold set}\label{sec:gold}

\paragraph{Sampling.} The gold set has 300 test-fold recordings in three quotas of 100: the
\emph{disagree} quota is drawn from \texttt{eval\_disagree}; the \emph{random} quota is a random
sample; the \emph{age} quota is stratified by self-reported age, 25 per bucket. In the random and
age quotas the share of recordings with a detector answer equals the population share (25 of
100). No user contributes more than one recording. %
The gold set is therefore \emph{enriched} with disagreements between self-report and the
detector: they make up one quota of three, against 0.018 of the labelled test recordings (546 of
31{,}107). It is not a random sample of the test fold, and pooled gold accuracies depend on this
mix; Sections~\ref{sec:baselines} and~\ref{sec:results} therefore report gold results by quota
and weighted to the population. %

\paragraph{Protocol.} Three listeners rated all 300 recordings blind, in a web tool that streamed
the audio and showed no metadata. Each recording had two questions: gender
(\emph{female}/\emph{male}/\emph{ambiguous}) and age (four buckets or \emph{cannot tell}).
The author is one of the three listeners; the other two are colleagues at the same
company. L1 (the author) is male, 35--44, a native speaker of Belarusian; L2 is female, 25--34,
a native speaker of English; L3 is male, 25--34, a native speaker of Estonian. None is a trained
phonetician. Recordings in all languages were rated, without filtering by
language.
Listeners took a median of 5--6\,s per recording and 28--43 minutes of active
work each. %
Labels are aggregated as follows. Gender is the majority of three, \emph{ambiguous} when all three
differ; a recording is \emph{unambiguous} when at least two listeners chose the same of female or
male. For age, \emph{cannot tell} answers are dropped; two or more of them give
\emph{undetermined}; otherwise the remaining answers must span at most one bucket and their
median (the lower one for two neighbours) is the label, else \emph{undetermined}.

\paragraph{Agreement.} Fleiss' $\kappa$ for gender (three classes) is 0.929, above the
0.8 threshold fixed in the project plan before training; all three listeners agree on 284 recordings. Krippendorff's ordinal
$\alpha$ for age is 0.723 over the 290 recordings with at least two age answers.
Ten recordings (0.033) are ambiguous in gender and 25 (0.083) undetermined in age
(Table~\ref{tab:gold}). Pairwise agreement on the exact age bucket is only 0.60--0.68, while
within one bucket it is 0.965--0.997 (Table~\ref{tab:pairs}). This is the practical ceiling for
any age predictor scored against a single listener.

\begin{table}[t]
\centering\footnotesize
\caption{Gold set by quota.}
\label{tab:gold}
\begin{tabular}{lrrrr}
\toprule
 & total & disagree & random & age \\
\midrule
recordings & 300 & 100 & 100 & 100 \\ %
unambiguous gender & 290 & 94 & 99 & 97 \\ %
ambiguous gender & 10 & 6 & 1 & 3 \\ %
undetermined age & 25 & 11 & 7 & 7 \\ %
gold female / male & 141 / 149 & 47 / 47 & 46 / 53 & 48 / 49 \\ %
gold 18--24/25--34/35--44/45+ & 28/74/119/54 & 6/22/43/18 & 9/27/37/20 & 13/25/39/16 \\ %
\bottomrule
\end{tabular}
\end{table}

\begin{table}[t]
\centering\small
\caption{Pairwise listener agreement with Wilson 95\% intervals~\cite{wilson1927}. L1 is the
author.}
\label{tab:pairs}
\begin{tabular}{lccc}
\toprule
pair & gender, same label ($n=300$) & age, same bucket & age, within-1 \\
\midrule
L1--L2 & \ciPairGenderOneTwo & \ciPairAgeOneTwo{} ($n=284$) & \ciPairAgeWOneTwo \\
L1--L3 & \ciPairGenderOneThree & \ciPairAgeOneThree{} ($n=284$) & \ciPairAgeWOneThree \\
L2--L3 & \ciPairGenderTwoThree & \ciPairAgeTwoThree{} ($n=286$) & \ciPairAgeWTwoThree \\
\bottomrule
\end{tabular}
\end{table}

\begin{figure}[t]
\centering
\includegraphics[width=\linewidth]{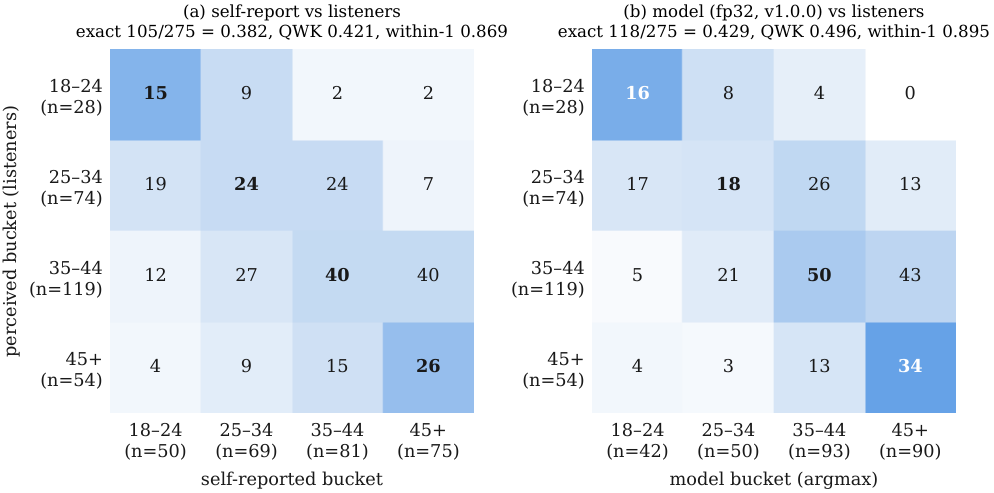}
\caption{Age on the 275 gold recordings with a determined perceived bucket: rows are the
listeners' median bucket, columns (a) the self-reported bucket and (b) the argmax of the model
(fp32 graph, calibration v1.0.0, as in Section~\ref{sec:results}); cells are counts, shading is
the row share; the tick labels give the row and column totals, that is the three bucket
distributions.}
\label{fig:conf}
\end{figure}

\paragraph{Self-report against perception.} On the 226 unambiguous gold recordings that have a
self-reported gender, self-report matches the listeners in \ciGoldSurveyGender: in the disagree
quota only in \ciGoldListenersSideSurvey, in the random and age quotas in \ciGoldSurveyOther.
For age, self-report matches the listeners' bucket in \ciGoldSurveyAge{} of the 275 determined
recordings and within one bucket in \ciGoldSurveyAgeW{} (Figure~\ref{fig:conf}a).
Perceived age is concentrated in the middle: of the 275 determined voices listeners put
28 / 74 / 119 / 54 in the four buckets, while the same speakers self-report 50 / 69 / 81 / 75
(Section~\ref{sec:results} compares the three distributions).
Of the ten ambiguous voices, five self-report female, four male and one has no
answer. %

\section{Baselines}\label{sec:baselines}

\paragraph{Third-party gender detector.} On the 136{,}150 labelled recordings with a valid
answer, its score reaches a ROC-AUC of 0.952 against self-reported gender and agrees with it on
0.921 [0.920; 0.922]: it calls 4{,}786 of 55{,}735 self-reported female recordings male and
5{,}961 of 80{,}415 self-reported male recordings female, with 267 ties at exactly 0.5. The AUC is
0.943--0.963 across age buckets and 0.968 on voice tests. %
It is not calibrated and has no ambiguous output.

\paragraph{Pitch threshold.} A single threshold on the detector's median pitch, fitted on the
training fold by Youden's $J$, gives \emph{male if pitch $\le$ 161\,Hz}; on the test fold it has an
AUC of 0.956 and an accuracy of 0.919 [0.912; 0.925]. %
Pitch exists only where the detector answered.

\paragraph{Legacy age-estimation API (discontinued).} On the 6{,}427 exported recordings it
scored, its bucket matches self-report in 0.327 [0.316; 0.339] of cases against 0.300 for the
majority class, within one bucket in 0.753. %
On the 284 test recordings it covers: \ciLegacyEvalSelf{} exact, \ciLegacyEvalSelfW{} within one
bucket. %
The sample is biased (early 2026, users who took the old test).

\paragraph{Majority class and linear probes.} We also report the majority class
(Table~\ref{tab:stage1}) and logistic regression on mean-pooled frozen features of small encoders
as references for what a cheap model gets. The best probe, on the sixth layer of WavLM-Base+,
reaches 0.509 exact and 0.894 within-one age accuracy on the stage-1 test part and 0.972 gender
accuracy on the 290 unambiguous gold voices; probes on the last WavLM-Base+ layer and on Whisper-tiny are lower
(0.464 and 0.424 exact). %

\paragraph{Baselines on the gold set.} Because the gold set is enriched with disagreements
(Section~\ref{sec:gold}), we report the baselines by quota. On the 142 of the 290 unambiguous
voices that have a detector answer, the detector is right in \ciGoldDetectorDisagree{} of the disagree quota and in
\knGoldDetectorOther{} of the random and age quotas (\ciGoldDetectorOther); the pitch threshold
reaches \ciGoldPitchDisagree{} and 48/48. %
A pooled accuracy over the gold set would mostly reflect the enrichment. Weighting the two strata
by their population share---detector and self-report disagree on 0.079 of the labelled recordings
with a detector answer (10{,}747 of 135{,}883, ties excluded)---gives an estimated detector accuracy
against listeners of 0.935, with a conservative 95\% interval of [0.862; 0.942] from the strata's
Wilson bounds. %
The detector is close to perception where it agrees with self-report and far from it where it
does not, which are exactly the cases the feature exists for; we use it only as a baseline, never
as a label.

\section{Method}\label{sec:method}

\paragraph{Input and heads.} The model sees 16\,kHz audio only: no survey field, no pitch, no
detector output is ever an input. Training uses a random 10\,s window, inference the first 15\,s
of speech. A pooled encoder representation goes through dropout (0.2), a 512-unit layer with GELU
and layer normalisation, then three heads: one gender logit (\pmale), an age head, and a
128-dimensional embedding. The age head is either CORAL~\cite{cao2020coral} (three rank-consistent
thresholds over four ordinal buckets) or a four-way softmax. The loss is the sum of a masked binary
cross-entropy for gender and a masked CORAL (or cross-entropy) loss for age; a missing label masks
its term. %

\paragraph{Stage 1: frozen encoders on 150k recordings.} To choose the age head and
the gender weighting cheaply, we extract per-layer mean and standard deviation of WavLM-Large and
of the Whisper-large-v3 encoder over a 150k stratified subset (149{,}271 usable recordings; 0.68\,h
and 1.58\,h on one GPU, 40.5\,GB of features) %
and train heads on top: 3 encoder settings (WavLM, Whisper, both) $\times$ 2 age heads $\times$ 4
gender weightings = 24 runs. The weightings down-weight recordings where self-report disagrees
with the detector (0.5 or 0.2) or with the pitch threshold (0.5), or use no weight.
Stage 1 uses square-root class weights for age.
All 24 runs exceed the gate of 0.9659, fixed in the project plan before training, gender AUC on the detector comparison set
(best 0.9948), and 23 of 24 also reach 0.95 accuracy on unambiguous gold. %
Table~\ref{tab:stage1} summarises the choice. CORAL beats softmax on within-one accuracy, MAE and
QWK for every encoder (softmax: 0.931/0.934/0.941 within-one, QWK 0.685/0.694/0.710 for
WavLM/Whisper/both), while softmax has a slightly higher exact accuracy for WavLM (0.569 vs.\ 0.548).
Whisper-based heads are slightly better on gold age (275 determined recordings), but within noise
(\ciGoldSOneWhisperAge{} for the best Whisper/CORAL head vs.\ \ciGoldSOneWavlmAge{} for
WavLM/CORAL). %
The gender weightings differ by 0--3 of the 290 unambiguous gold recordings with no consistent direction, so the end-to-end model
uses none. %

\begin{table}[t]
\centering\footnotesize
\caption{Stage 1 (frozen encoders, 150k subset), CORAL age head: mean over the four gender
weightings on the test part of the subset (\texttt{eval\_self}, per recording) and on gold (age:
275 determined recordings; gender: 290 unambiguous). The
softmax head is lower on within-1, MAE and QWK for every encoder (text).}
\label{tab:stage1}
\begin{tabular}{llrrrrrr}
\toprule
encoder & age head & age acc & within-1 & MAE & QWK & gold age acc & gold gender acc \\
\midrule
WavLM-Large & CORAL & 0.548 & 0.937 & 0.520 & 0.711 & 0.407 & 0.953 \\ %
Whisper-large-v3 & CORAL & 0.562 & 0.946 & 0.497 & 0.719 & 0.470 & 0.971 \\ %
both & CORAL & 0.566 & 0.946 & 0.493 & 0.733 & 0.407 & 0.961 \\ %
\midrule
\multicolumn{2}{l}{majority class} & 0.320 & 0.841 & 0.839 & 0.000 & 0.433 & 0.514 \\ %
\bottomrule
\end{tabular}
\end{table}

\begin{figure}[t]
\centering
\includegraphics[width=0.49\linewidth]{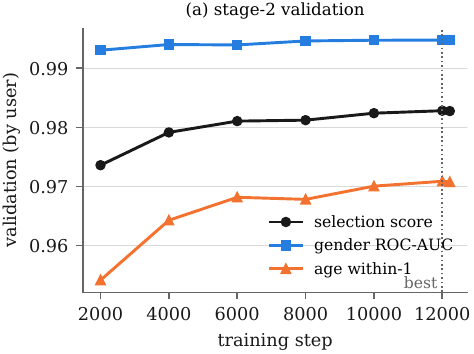}\hfill
\includegraphics[width=0.49\linewidth]{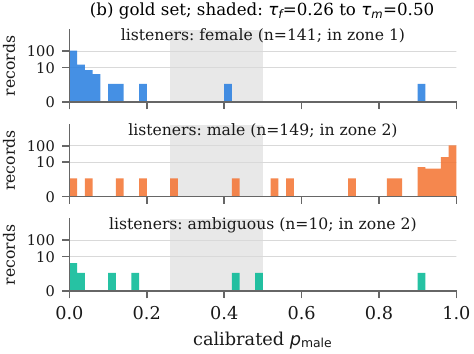}
\caption{(a) Stage-2 validation (per user) every 2{,}000 steps and at the end of the second epoch
(step 12{,}220): selection score, gender AUC and age within-one accuracy; the selected step is
12{,}000 (score 0.9828). %
(b) Calibrated \pmale{} on the gold set by the listeners' label (log scale); the shaded band is the
ambiguous zone $(\tauf, \taum) = (0.26, 0.50)$. Inside the zone: 1 of 141 female, 2 of 149 male and
2 of 10 ambiguous voices. %
}
\label{fig:stage2}
\end{figure}

\paragraph{Stage 2: end-to-end model.} The end-to-end model is WavLM-Base+ (12 layers, 94.8\,M
parameters with the heads) %
pooled from its last layer, chosen over a learned layer sum at parity in two 500-step runs.
It is fine-tuned end to end on all labelled training recordings for two epochs: batch 128, fp16,
gradient checkpointing, learning rate $10^{-3}$ for the heads and $5\cdot10^{-5}$ for the top
encoder layer with layer-wise decay 0.9, a warm-up over 0.02 of the steps and cosine decay, additive noise at
15--30\,dB SNR, and no time masking. Pitch shift, speed perturbation and time stretch are
excluded because they change the target. A sampler balances female and male 1:1 and draws age
buckets with temperature 0.5; recordings without a gender label keep their natural share. A
checkpoint is selected by the mean of gender AUC and age within-one accuracy on the validation
users. %
From stage 1 it takes the CORAL age head, the decision to use no gender weighting and, as a warm
start, the CORAL thresholds of the best stage-1 WavLM/CORAL head (below); the encoder is WavLM-Base+
rather than a large one because inference has to fit the CPU budget of Section~\ref{sec:deploy}
(a 2-vCPU task, a p95 of at most 10\,s per recording under load), which the 94.8\,M-parameter
Base+ model meets with little margin (p95 8.0\,s for one task under load,
Table~\ref{tab:deploy}), while WavLM-Large has about three times as many parameters; its CPU
latency was not measured.
Figure~\ref{fig:stage2}a shows the validation curve.

\paragraph{CORAL thresholds need a warm start.} A smoke run on the 150k subset exposed a failure
mode: with a freshly initialised head at the encoder's learning rate the three CORAL thresholds
barely moved (first bias $2\cdot10^{-4}$, gaps $\approx 1.0$ against $\approx 1.8$ in stage 1),
and the model never predicted 25--34 or 35--44 on validation (age accuracy 0.408 on the test
part). %
The ranking was learned---a diagnostic prior rescaling on test gave 0.551---but the thresholds
were not. %
A higher head learning rate alone left the middle buckets below 0.15 of predictions; initialising
the thresholds from the best stage-1 WavLM/CORAL head fixed it (500-step runs: test age accuracy
0.467 vs.\ 0.436, middle-bucket shares 0.20 and 0.22). %

\paragraph{Calibration and the ambiguous zone.} Gender is calibrated by temperature
scaling~\cite{guo2017calibration} on validation: $T_g = 1.171$, ECE from 0.0091 to 0.0047. Age
uses a temperature $T_a = 1.061$ together with a prior correction
$p'_k \propto p_k\,\pi_k/\tilde\pi_k$~\cite{saerens2002adjusting}, where $\pi$ is the natural
training distribution of age buckets (0.199/0.221/0.314/0.267) and $\tilde\pi$ the sampler's
(0.214/0.237/0.286/0.263); validation NLL drops from 0.8925 to 0.8890 (0.8917 without the prior
term). %
The gender label is \emph{male} if $\text{\pmale} \ge \taum$, \emph{female} if
$\text{\pmale} \le \tauf$, else \emph{ambiguous}. The thresholds are fitted on gold: the narrowest
zone such that accuracy outside the zone is at least 0.98 and at most 0.10 of the unambiguous gold
voices fall inside. This gives $\tauf = 0.26$, $\taum = 0.50$: the zone opens only on the female
side of 0.5. %
Age is shown as the argmax bucket and as the shortest run of adjacent buckets holding at least
0.8 of the mass (e.g.\ ``sounds 25--44''). A recording that is silent, shorter than 3\,s after
trimming or below 5\,dB SNR is flagged \emph{hide}. %

\section{Results}\label{sec:results}

All numbers in this section are for the fp32 graph of the selected checkpoint with the
calibration of Section~\ref{sec:method} (v1.0.0), as in the first version of this report,
except Section~\ref{sec:shadow}, which is the production service, and the lower block of
Table~\ref{tab:paired}, which is the production model. The production model differs in two ways, an int8 encoder (Section~\ref{sec:deploy}) and the
threshold shift of calibration v1.0.1; Table~\ref{tab:shift} gives the age numbers of the
production model on the same sets. All numbers are on held-out users, with calibrated outputs
unless stated otherwise; 95\% intervals are Wilson intervals~\cite{wilson1927} on proportions;
the interval on the gold ROC-AUC follows Hanley and McNeil~\cite{hanley1982auc}.

\subsection{Gender}

\begin{table}[t]
\centering\footnotesize
\caption{Gender. Self-report is the reference on the first rows, listeners on the gold rows.
``Outside zone'': accuracy outside the ambiguous zone (in-sample: the zone is fitted on gold); ``in zone'': share of recordings in it. Gold is enriched with disagreements; self-report on gold is compared pairwise in Table~\ref{tab:paired}. $^{*}$As in Table~\ref{tab:splits}, without 26 recordings whose audio was missing or shorter than 3\,s after trimming; for the same reason \texttt{eval\_disagree} has 543 recordings of 347 users here against 546 of 349 in Table~\ref{tab:splits}. $^{\dagger}$Strata weighted 0.079 / 0.921 (disagree / agree), their shares among labelled recordings \emph{with a detector answer}; Table~\ref{tab:paired} weights 0.018 / 0.982, the shares among \emph{all} labelled test recordings. The weights differ because the populations differ, not by error.}
\label{tab:gender}
\setlength{\tabcolsep}{3.1pt}
\begin{tabular}{lrllll}
\toprule
set & $n$ & ROC-AUC & accuracy & outside zone & in zone \\
\midrule
\texttt{eval\_self}, per rec. & 30{,}454 & 0.9923 & 0.9735 & 0.9786 & 0.012 \\ %
\texttt{eval\_self}, per user & 6{,}178 & 0.9957 & 0.9796 & 0.9866 & 0.019 \\ %
\texttt{eval\_disagree}, per rec. & 543 & 0.9047 & \ciDisagreeAcc & \\ %
\texttt{eval\_disagree}, per user & 347 & 0.9658 & \ciDisagreeAccUser & \\ %
\midrule
detector set$^{*}$: model, raw & 6{,}887 & 0.9942 & & \\ %
\quad third-party gender detector & 6{,}887 & 0.9522 & & \\ %
\quad pitch threshold & 6{,}887 & 0.9559 & & \\ %
\midrule
gold, unambiguous: model & 290 & \ciGoldModelAUC & \ciGoldModelGender & \ciGoldModelOutside & \knGoldModelInZoneUnamb{} \\ %
\quad disagree quota & 94 & & \ciGoldModelDisagree & \\ %
\quad detector, disagree quota & 94 & & \ciGoldDetectorDisagree & \\ %
\quad detector, other quotas & 48 & & \ciGoldDetectorOther & \\ %
\quad detector, population-weighted$^{\dagger}$ & & & 0.935 & \\ %
\bottomrule
\end{tabular}
\end{table}

Table~\ref{tab:gender} summarises gender. Against self-report the model reaches an AUC of 0.992
and an ECE of 0.0075 after calibration (target 0.03). %
On the \vEsGenderN{} test recordings (\texttt{eval\_self}) with a self-reported gender, the int8
graph of the production model has an AUC of \vEsEightAucFour{} against \vEsFpAuc{} for the fp32
graph on the same recordings. %
On the detector comparison set it ranks male and female recordings wrongly in 0.006 of pairs
against 0.048 for the detector and 0.044 for the pitch threshold (AUC 0.994 vs.\ 0.952 and
0.956). %
This set has 6{,}887 recordings rather than the 6{,}913 of Table~\ref{tab:splits}: when the audio
was fetched, 13 of the 6{,}913 files were no longer in storage, and 13 recordings were shorter
than 3\,s after silence trimming (1.14--2.95\,s), so stage 2 never evaluated them.

On \texttt{eval\_disagree}, where self-report and the detector disagree by construction, the
model sides with self-report in \ciDisagreeAcc{} of recordings and with the detector in
\ciDisagreeWithDetector. %
On gold, where listeners are the reference, it is right on \ciGoldModelGender{} of the 290
unambiguous voices (\knGoldModelGender{}). %
Because the gold set is enriched, we compare the model with self-report pairwise, on the 226
unambiguous voices that have a self-reported gender (Table~\ref{tab:paired}). The model is right
on \ciGoldModelPaired{} and self-report on \ciGoldSurveyGender{} (exact McNemar $p = 0.001$; 16
against 2 discordant voices), but almost all of the difference lies in the disagree quota (15
against 2, $p = 0.002$); in the random and age quotas the two differ by one voice ($p = 1.000$).
Weighted to the population, where the disagree stratum is 0.018 of labelled test recordings, the
estimates are 0.984 for the model and 0.974 for self-report, with overlapping intervals. The model
is thus clearly closer to perception where self-report and the detector disagree, and
indistinguishable from self-report elsewhere. %
The production model (int8 encoder, v1.0.1) gives the same picture (lower block of
Table~\ref{tab:paired}): it is right on \vGoldEightGAllModel{} of the \vGoldEightGAllN{} voices
(\vGoldEightGAllOnlyModel{} against \vGoldEightGAllOnlySurvey{} discordant, $p =
\vGoldEightGAllP$), \vGoldEightGDisOnlyModel{} against \vGoldEightGDisOnlySurvey{} of them in the
disagree quota and \vGoldEightGOthOnlyModel{} against \vGoldEightGOthOnlySurvey{} elsewhere.
\enlargethispage{\baselineskip}%
Weighted to the population, recomputed for this graph, the estimates are
\vGoldEightGenderWModel{} and \vGoldEightGenderWSurvey. %

\begin{table}[t]
\centering\footnotesize
\caption{Gender against listeners, model and self-report on the same unambiguous gold voices.
``Model only'' / ``self-report only'': voices that only one of the two gets right; $p$: exact
McNemar test. Population-weighted: strata weighted by the share of \texttt{eval\_disagree} among
labelled test recordings (0.018; this differs from the 0.079 of Section~\ref{sec:baselines},
which is the share among recordings with a detector answer); intervals combine the strata's Wilson
bounds (conservative). Upper block: fp32 checkpoint with v1.0.0, as in the rest of this section;
lower block: the production model (int8 encoder, v1.0.1) on the same voices.}
\label{tab:paired}
\setlength{\tabcolsep}{4pt}
\begin{tabular}{lrllrrr}
\toprule
quota & $n$ & model & self-report & model only & self-report only & $p$ \\
\midrule
\multicolumn{7}{l}{\emph{fp32 checkpoint, v1.0.0}} \\
disagree & 94 & \ciGoldModelDisagree & \ciGoldListenersSideSurvey & 15 & 2 & 0.002 \\
random + age & 132 & \ciGoldModelPairedOther & \ciGoldSurveyOther & 1 & 0 & 1.000 \\
all & 226 & \ciGoldModelPaired & \ciGoldSurveyGender & 16 & 2 & 0.001 \\
\midrule
population-weighted & & 0.984~[0.946;\,0.996] & 0.974~[0.932;\,0.990] & & & \\
\midrule
\multicolumn{7}{l}{\emph{production model: int8 encoder, v1.0.1}} \\
disagree & \vGoldEightGDisN & \vGoldEightGDisModel~\vGoldEightGDisModelCi & \ciGoldListenersSideSurvey & \vGoldEightGDisOnlyModel & \vGoldEightGDisOnlySurvey & \vGoldEightGDisP \\
random + age & \vGoldEightGOthN & \vGoldEightGOthModel~\vGoldEightGOthModelCi & \ciGoldSurveyOther & \vGoldEightGOthOnlyModel & \vGoldEightGOthOnlySurvey & \vGoldEightGOthP \\
all & \vGoldEightGAllN & \vGoldEightGAllModel~\vGoldEightGAllModelCi & \ciGoldSurveyGender & \vGoldEightGAllOnlyModel & \vGoldEightGAllOnlySurvey & \vGoldEightGAllP \\
\midrule
population-weighted & & \vGoldEightGenderWModel~\vGoldEightGWModelCi & \vGoldEightGenderWSurvey~\vGoldEightGWSurveyCi & & & \\
\bottomrule
\end{tabular}
\end{table}

Seven of the 290 unambiguous voices are misclassified at the 0.5 threshold; six of them are voices
heard as male that the model places on the female side. %

\paragraph{The ambiguous zone.} The gold set entered model development twice: gender accuracy on
unambiguous gold was one of the stage-1 gates read when choosing the set-up
(Section~\ref{sec:method}), and the zone thresholds are fitted on it. Gold numbers for the zone
are therefore in-sample. With $\tauf = 0.26$ and $\taum = 0.50$, 3 of the 290 unambiguous gold
voices fall into the zone and accuracy outside it is \ciGoldModelOutside{} (in-sample).
A leave-one-out check refits the thresholds on 289 voices with the same rule and applies them to
the held-out one: 284 of the 290 folds choose the same thresholds (the other six 0.43/0.50);
out of sample, accuracy outside the zone is \ciLooOutside{} and \knLooInZone{} voices
(\ciLooInZone) fall inside. %
The zone catches only 2 of the 10 voices listeners call ambiguous (\ciGoldAmbInZone); of the
eight it misses, the model calls seven female. %
With ten ambiguous voices, this is an observation rather than a measurement. Figure~\ref{fig:stage2}b
shows the full distribution of \pmale{} on gold.

\subsection{Age}

\begin{table}[t]
\centering\footnotesize
\caption{Age, fp32 graph, calibration v1.0.0. Self-report is the reference on
\texttt{eval\_self}; listeners' median bucket on gold (275 determined recordings). Exact
accuracy and quadratically weighted kappa (QWK) are the main metrics; within one bucket is
auxiliary, since a constant reaches 0.80--0.90 on it. The constant is 35--44, the majority
bucket of the training fold; its QWK is 0 by construction.}
\label{tab:age}
\setlength{\tabcolsep}{3.5pt}
\begin{tabular}{lrllll}
\toprule
set / predictor & $n$ & exact & QWK & within-1 & MAE \\
\midrule
\texttt{eval\_self}, per recording: model & 43{,}447 & 0.5895 & \vTeightRecQwk & 0.9548 & 0.460 \\ %
\texttt{eval\_self}, per user: model & 8{,}481 & 0.6358 & \vTeightUserQwk & 0.9673 & 0.400 \\ %
\quad 18--24 & 8{,}476 & 0.741 & & 0.917 & \\ %
\quad 25--34 & 9{,}960 & 0.373 & & 0.947 & \\ %
\quad 35--44 & 13{,}832 & 0.552 & & 0.971 & \\ %
\quad 45+ & 11{,}179 & 0.714 & & 0.970 & \\ %
\quad constant 35--44 & 43{,}447 & 0.318 & 0 & 0.805 & \\ %
\quad legacy age-estimation API & 284 & \ciLegacyEvalSelf & \vTeightLegacyQwk & \ciLegacyEvalSelfW & \\ %
\midrule
gold: model & 275 & \ciGoldModelAge & \vTeightGoldModelQwk & \ciGoldModelAgeW & \\ %
\quad self-report & 275 & \ciGoldSurveyAge & \vTeightGoldSurveyQwk & \ciGoldSurveyAgeW & \\ %
\quad constant 35--44 & 275 & \ciGoldMajorityAge & 0 & \ciGoldMajorityAgeW & \\ %
\quad listener pairs & 284--286 & 0.602--0.675 & \vListenerPairsQwkMin--\vListenerPairsQwkMax & 0.965--0.997 & \\ %
\bottomrule
\end{tabular}
\end{table}

Against self-report the model meets every age target set before training: 0.590 exact
(target 0.55), 0.955 within one bucket (0.92) and an MAE of 0.46 buckets
(0.50). %
The outer buckets are recognised well and the middle ones poorly: 25--34 is exact in only 0.373
of recordings, but within one bucket in 0.947 (Table~\ref{tab:age}). This is why the product
shows a range rather than a bucket. Per-user metrics are better than per-recording ones (0.636
vs.\ 0.590 exact). %
Accuracy is 0.614 on female and 0.563 on male voices; with the female age mix the male figure is
0.576, a gap of 0.038 instead of 0.051. %
The model's argmax puts 0.203 / 0.169 / 0.341 / 0.287 of the \texttt{eval\_self} recordings in the
four buckets against 0.195 / 0.229 / 0.318 / 0.257 in the survey: on held-out users it
under-predicts 25--34 (0.169 against 0.229) and leans older on average. %

\paragraph{Against listeners.} On the 275 gold recordings with a determined age the model matches
the listeners' bucket in \ciGoldModelAge{} (QWK \vTeightGoldModelQwk) and within one bucket in
\ciGoldModelAgeW; self-report reaches \ciGoldSurveyAge{} (QWK \vTeightGoldSurveyQwk) and
\ciGoldSurveyAgeW, although the model was trained on self-report (Figure~\ref{fig:conf}b).
On the same 275 recordings the paired difference is not significant for this graph: exact, the
model alone is right on 49 and self-report alone on 36 (McNemar $p = \vGoldAgePairedExactP$); within one bucket,
20 against 13 ($p = \vGoldAgePairedWoneP$). %
Table~\ref{tab:goldfour} gives the production~model.

\paragraph{Three age distributions.} Survey, listeners and model distribute the same 275 voices
differently (the column and row totals of Figure~\ref{fig:conf}). With the buckets numbered 0--3,
the mean bucket is \vGoldMeanSurvey{} for the survey, \vGoldMeanListeners{} for the listeners and
\vGoldMeanModel{} for the model. The survey is the widest: it puts \vGoldCountSurveyA{} voices in
18--24 and \vGoldCountSurveytop{} in 45+, where the listeners put \vGoldCountListenersA{} and
\vGoldCountListenerstop. The listeners compress voices towards 25--44: \vGoldMiddleListeners{} of
their labels fall there, against \vGoldMiddleSurvey{} of the survey answers and
\vGoldMiddleModel{} of the model's. The model is shifted up: it puts \vGoldCountModeltop{} voices
in 45+, and of the 119 voices perceived as 35--44 it puts 43 in 45+.
Two features of our protocol may contribute to the compression: all three listeners are 25--44
themselves, and the label is the median of three answers, which pulls towards the middle
buckets. A perceptual age target built from such labels would inherit both, so it should be
built from more and more varied listeners and from the full distribution of their answers rather
than its median.

\paragraph{The constant baseline and within-one accuracy.} The constant prediction 35--44, the
majority bucket of the training fold, scores \ciGoldMajorityAge{} exact and \ciGoldMajorityAgeW{}
within one bucket on gold, as high as the model, with a QWK of 0. This is not an artefact of the
age-stratified quota: on the random quota alone it scores \vConstRandomExact{} and
\vConstRandomWone{} ($n = \vConstRandomN$). %
It is a weakness of within-one accuracy with four buckets: each middle bucket is within one of
three buckets, so on voices concentrated in 25--44 a constant middle guess is within one bucket
almost always. On \texttt{eval\_self} the same constant reaches 0.805 within one bucket
(Table~\ref{tab:age}), and Table~\ref{tab:shift} gives it for every set. We therefore read exact
accuracy and QWK as the main age metrics and within-one accuracy as auxiliary. The meaningful
references are self-report, which a product could show instead, and the listeners' own pairwise
agreement (exact 0.60--0.68, QWK \vListenerPairsQwkMin--\vListenerPairsQwkMax), which bounds any
single-reference score. All intervals on gold overlap; the age-versus-listeners comparison is an
observation, not a target. Errors of two or more buckets occur on 29 of the 275
recordings. %

\subsection{A public model and a linear probe}\label{sec:probe}

Table~\ref{tab:probe} puts the end-to-end model next to two references. The first is the public age and
gender model of~\cite{burkhardt2023agegender} (wav2vec2-large-robust fine-tuned on aGender, Common
Voice, TIMIT and VoxCeleb2; licence CC BY-NC-SA 4.0, used here for evaluation only), run on the
same preprocessed audio as the end-to-end model: its gender score is $P(\text{male})/(P(\text{female}) +
P(\text{male}))$ of its three-way head (female, male, child), and its age in years is binned into
our four buckets. It is scored on gold and on a random sample of 5{,}000 \texttt{eval\_self}
recordings, one per user, no gold user, fixed seed. %
The second is logistic regression on frozen features of the end-to-end model's own encoder, WavLM-Base+,
scored in stage 1 on the test part of the stage-1 subset (16{,}741 recordings) and on gold.

The public model is below the end-to-end model everywhere: against self-report its gender AUC is 0.977
against 0.992 and its exact age accuracy 0.420 against 0.597; against listeners its gender
accuracy is 0.931 against 0.976 on the 290 unambiguous voices, and its age accuracy 0.367 against
0.429 on the 275 determined ones, with overlapping intervals and below self-report (0.382). It
was trained on read and broadcast speech with years as the target; 0.027 of the sample get a child
probability above 0.5. %
Against the probe, fine-tuning pays off for age against self-report (0.597 against 0.509 exact,
0.960 against 0.894 within one bucket) and for the gender ranking against self-report (AUC 0.993
against 0.989). On gold gender it does not: the end-to-end model and the sixth-layer probe are right on 283
and 282 of the 290 unambiguous voices. On gold age the end-to-end model is ahead of both probes, but the
intervals overlap.

\begin{table}[t]
\centering
\caption{The end-to-end model (fp32, v1.0.0) against a public model\protect\footnotemark[1]~\cite{burkhardt2023agegender}, linear probes on
frozen WavLM-Base+ features (stage 1) and self-report, on three sets. (a) A random sample of
5{,}000 \texttt{eval\_self} recordings, one per user (3{,}589 with a gender label). (b) The test
part of the stage-1 subset, 16{,}741 recordings (the set of Table~\ref{tab:stage1}); the end-to-end model's
0.597 exact here and in (a) is not a discrepancy with the 0.590 of Table~\ref{tab:age}, which is
on all 43{,}447 \texttt{eval\_self} recordings. (c) Gold against listeners: gender on the 290
unambiguous voices (self-report: the 226 of them with a self-reported gender), age on the 275 with
a determined bucket. Wilson 95\% intervals; Hanley--McNeil for AUC (none in (b), where class sizes per predictor
were not computed); in (b) the intervals use 10{,}928 / 16{,}556 labelled recordings for the
end-to-end model and 11{,}002 / 16{,}656 for the stage-1 features (gender / age). MAE in buckets.}
\label{tab:probe}
\scriptsize\setlength{\tabcolsep}{2.5pt}
\begin{tabular}{llllll}
\toprule
predictor & gender AUC & gender acc & age exact & age within-1 & age MAE \\
\midrule
\multicolumn{6}{l}{\emph{(a) \texttt{eval\_self} sample, against self-report}} \\
public model & 0.977~[0.972;\,0.981] & 0.941~[0.933;\,0.948] & 0.420~[0.406;\,0.434] & 0.812~[0.801;\,0.823] & 0.806 \\ %
end-to-end model & 0.992~[0.989;\,0.995] & 0.968~[0.961;\,0.973] & 0.597~[0.583;\,0.610] & 0.954~[0.948;\,0.959] & 0.453 \\ %
\midrule
\multicolumn{6}{l}{\emph{(b) stage-1 subset test, against self-report}} \\
probe, last layer & 0.985 & 0.959~[0.955;\,0.962] & 0.464~[0.457;\,0.472] & 0.858~[0.853;\,0.863] & 0.702 \\ %
probe, layer 6 & 0.989 & 0.971~[0.968;\,0.974] & 0.509~[0.502;\,0.517] & 0.894~[0.889;\,0.898] & 0.613 \\ %
end-to-end model & 0.993 & 0.979~[0.976;\,0.981] & 0.597~[0.590;\,0.605] & 0.960~[0.957;\,0.963] & 0.446 \\ %
\midrule
\multicolumn{6}{l}{\emph{(c) gold, against listeners}} \\
public model & 0.982~[0.966;\,0.997] & 0.931~[0.896;\,0.955] & 0.367~[0.312;\,0.426] & 0.833~[0.784;\,0.872] & 0.807 \\ %
probe, last layer & & \ciGoldProbeLast & \ciGoldProbeLastAge & \ciGoldProbeLastAgeW & \\ %
probe, layer 6 & & \ciGoldProbeSix & \ciGoldProbeSixAge & \ciGoldProbeSixAgeW & \\ %
end-to-end model & \ciGoldModelAUC & \ciGoldModelGender & \ciGoldModelAge & \ciGoldModelAgeW & 0.691 \\ %
self-report & & \ciGoldSurveyGender & \ciGoldSurveyAge & \ciGoldSurveyAgeW & 0.771 \\ %
\bottomrule
\end{tabular}
\end{table}

\subsection{Slices, robustness and text invariance}

\begin{figure}[t]
\centering
\includegraphics[width=\linewidth]{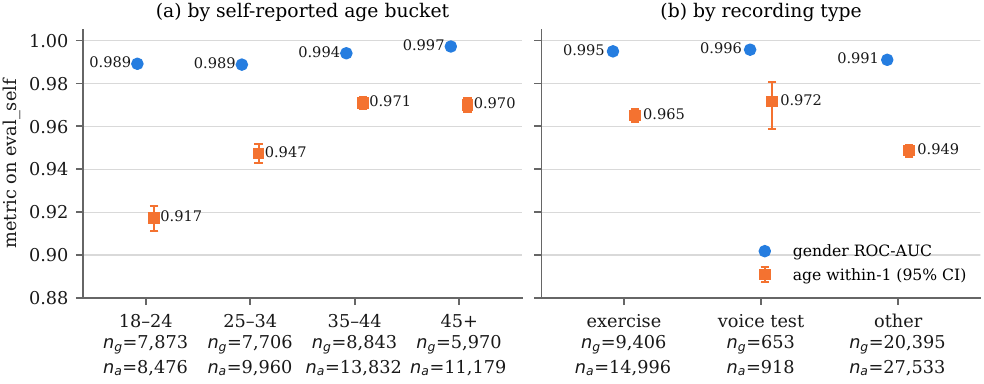}
\caption{Gender ROC-AUC and age within-one accuracy on \texttt{eval\_self} (calibrated, per
recording) by self-reported age bucket and by recording type; $n_g$ and $n_a$ are the recordings
with a gender and an age label. Intervals are Wilson 95\%; no interval is drawn for the AUC (class
sizes per slice were not computed).}
\label{fig:slices}
\end{figure}

\paragraph{Slices.} Figure~\ref{fig:slices} breaks gender AUC and age within-one accuracy down by
self-reported age and by recording type. Gender AUC stays between 0.989 and 0.997 in every
slice; age within-one is lowest for 18--24 (0.917). Voice tests, the recording type the product
targets first, reach a gender accuracy of \ciTestTypeGenderAcc{} and an age within-one accuracy of
\ciTestTypeAgeW. %

\paragraph{Invariances.} On 2{,}000 test recordings, $\pm6$\,dB of volume changes \pmale{} by
0.0030 and 0.0013 on average, and trimming 0.5\,s at either end by 0.0037 and 0.0029, within the
limits of 0.01 and 0.02 fixed in the project plan before training; the age argmax changes on 0.028--0.076 of recordings.
As a sensitivity test (never as augmentation), shifting pitch by $-2$, $-1$, $+1$, $+2$ semitones
changes the mean \pmale{} by $+0.144$, $+0.043$, $-0.016$, $-0.071$: lower pitch sounds more male
on average, but the change is monotone for only \ciPitchShiftMonotone{} of 300 recordings.

\footnotetext[1]{Evaluated under the model's CC BY-NC-SA 4.0 licence for research comparison only;
the model is not used in any product. The authors have been contacted about this use.}
\paragraph{Text.} Exercise texts could leak through the choice of exercise. We transcribed the
first 10\,s of all 43{,}509 test recordings with Whisper-tiny, grouped them into 166 texts and,
keeping one recording per user and text, compared the prediction distribution of every text group
with its cell (task $\times$ self-reported class) against a permutation null. For gender no cell
of 36 is significant at $p < 0.01$ (largest total-variation distance 0.054); for age 2 of 38 are
(largest 0.179), against 0.4 expected by chance. %
We read the age result as a weak dependence on the choice of exercise rather than on its words.

\subsection{Production traffic}\label{sec:shadow}

The app's backend journals every call to the service, successes and errors alike
(Section~\ref{sec:deploy}). From 2026-11-23 to 2026-12-15 it made 61{,}168 calls on 59{,}724
recordings of 16{,}762 users. %
For the first day the integration ran in shadow mode: users kept the existing answers and the
model's answer was only stored. From 2026-11-24 the backend shows the model's answer to the
user; 54{,}953 of the calls are such live calls.
Of the recordings, 0.987 received an answer. Of the calls, 0.0187 failed: 0.0128 were rejected
as too short or too long (HTTP 422) or not found, 0.0050 failed to connect, 0.0008 met an overloaded
service (HTTP 503) and 0.0002 timed out. No recording reached the give-up state of five
retryable failures within 24\,h; 232 recordings (0.004) ended with retryable failures only.
The request latency measured by the backend is 2.73\,s at the median and 3.65\,s at the 95th
percentile in shadow mode, and 3.63 / 6.05\,s with users waiting.

\begin{table}[t]
\centering\small
\caption{Model answers on production traffic, 2026-11-23 to 2026-12-15, one answer per
recording (its first successful call), by exercise. Shares of recordings.}
\label{tab:traffic}
\begin{tabular}{lrrrrrrrr}
\toprule
exercise & recordings & female & male & ambiguous & 18--24 & 25--34 & 35--44 & 45+ \\
\midrule
all & 58{,}935 & 0.448 & 0.545 & 0.007 & 0.117 & 0.115 & 0.346 & 0.421 \\ %
voice test & 43{,}590 & 0.403 & 0.593 & 0.004 & 0.039 & 0.099 & 0.371 & 0.491 \\ %
onboarding & 13{,}087 & 0.582 & 0.402 & 0.016 & 0.389 & 0.172 & 0.263 & 0.177 \\ %
age test & 1{,}248 & 0.578 & 0.413 & 0.010 & 0.050 & 0.093 & 0.353 & 0.504 \\ %
other test & 1{,}010 & 0.505 & 0.480 & 0.015 & 0.060 & 0.108 & 0.355 & 0.476 \\ %
\bottomrule
\end{tabular}
\end{table}

Table~\ref{tab:traffic} shows the answers; on their own they describe the model's output, not its
accuracy. The quality check hides 0.005 of recordings. %
The ambiguous zone takes 0.007 of recordings, against \knGoldModelZoneAll{} of all 300 gold voices
(\ciGoldModelZoneAll) for the same model; the gold set is not a sample of the traffic and is
enriched with disagreements between self-report and the detector (Section~\ref{sec:gold}), so the
comparison is qualitative. %
On onboarding recordings the model answers younger and more often female than on voice tests.
Shadow-mode and live calls give the same distributions within 0.02.

\paragraph{Age on production traffic.} The model's age answers on production traffic lean older
than the training population: 0.117 / 0.115 / 0.346 / 0.421 of recordings in the four buckets,
against 0.199 / 0.221 / 0.314 / 0.267 in the training fold. %
The exercise mix differs as well (production traffic is 0.74 voice tests, 43{,}590 of 58{,}935
recordings), so the training population is a reference point, not a control group.
This is either a different audience or the same upward shift the model shows on gold
(Figure~\ref{fig:conf}b); the answers alone cannot tell the two apart. The survey age of the same
users can, for the 0.64 of answered recordings whose users have one (37{,}761 of 58{,}935;
Table~\ref{tab:prodage}); the conclusions below hold for them. %
The survey value is the one in the database copy, not the one at the time of recording; a user
may have changed it since, and the effect is not measured.
Their survey buckets are themselves much older than the training population (0.038 / 0.172 /
0.381 / 0.409). For 45+ the share rises by $+0.142$ from the training population to the survey
(0.267 $\to$ 0.409) and by a further $+0.091$ from the survey to the model's answers
($\to$ 0.500): the larger part of the shift is the audience. On top of it the model moves voices
one bucket up, and puts 5{,}353 of the 14{,}393 self-reported 35--44 recordings in 45+. Agreement
with the survey is 0.608 exact and 0.963 within one bucket, of the same order as the test fold
(0.590 and 0.955), whose exercise mix differs, and is 0.600~[0.568;\,0.631] exact on age tests
($n=924$). %
On onboarding the survey is almost absent (617 of 13{,}087 recordings), so the onboarding answers
in Table~\ref{tab:traffic} have no reference. Section~\ref{sec:shift} corrects the part of the shift
that lies in the model.

\begin{table}[t]
\centering\small
\caption{Model age bucket against the survey age of the same user on production traffic
(recordings whose user has a survey age; first successful call).}
\label{tab:prodage}
\begin{tabular}{lrrrrr}
\toprule
survey $\backslash$ model & 18--24 & 25--34 & 35--44 & 45+ & total \\
\midrule
18--24 & 628 & 449 & 304 & 55 & 1{,}436 \\
25--34 & 695 & 1{,}831 & 3{,}215 & 748 & 6{,}489 \\
35--44 & 150 & 1{,}120 & 7{,}770 & 5{,}353 & 14{,}393 \\
45+ & 23 & 128 & 2{,}561 & 12{,}731 & 15{,}443 \\
\midrule
total & 1{,}496 & 3{,}528 & 13{,}850 & 18{,}887 & 37{,}761 \\
\bottomrule
\end{tabular}
\end{table}

\section{External and production validation}\label{sec:validation}

This section is new in the second version of the report. It checks the model on two public corpora (Section~\ref{sec:public}), follows the threshold shift
proposed in the first version, from its fit to \vLiveDays{} days of live use
(Section~\ref{sec:shift}), and breaks the error down by spoken language
(Section~\ref{sec:languages}).

\subsection{Public corpora}\label{sec:public}

\paragraph{Set-up.} Unlike Section~\ref{sec:results}, this section is about the production
model: the int8 encoder with the fp32 head and the calibration of Section~\ref{sec:shift}
(v1.0.1). Where the fp32 graph of the same checkpoint is shown for reference, a column says which
graph a number is for. Both get the same preprocessing as the service (Section~\ref{sec:method}). The fp32
graph runs on a GPU with reduced-precision matrix multiplication disabled, which keeps its
logits equal to a CPU run up to rounding. Nothing is fine-tuned or recalibrated on these
corpora. The corpora and their licences are described in Section~\ref{sec:data}.
\begin{itemize}
\item \emph{VoxCeleb Enriched}~\cite{hechmi2021voxceleb}, on VoxCeleb2
  audio~\cite{chung2018voxceleb2}. The published age test lists \vVoxAgeListed{} speakers, one
  video and one age per speaker. The ages are estimated, not reported: the upload year of the
  video minus the speaker's birth year, accurate to about $\pm2$ years. We drop the
  \vVoxAgeBelowEighteen{} speakers younger than 18, map years to our buckets and score every
  utterance of the listed video, which leaves \vVoxAgeSpk{} speakers and \vVoxAgeUtt{}
  utterances (a median of \vVoxUttPerSpkMedian{} per speaker, at most \vVoxUttPerSpkMax). The gender
  test has \vVoxGenderSpk{} speakers, half of them female. We take at most
  \vVoxGenderMaxPerSpk{} utterances per speaker, with a fixed seed: \vVoxGenderUtt{} utterances.
  The median duration is \vVoxDurMedian\,s, interviews from video.
\item \emph{Common Voice 28.0, English}~\cite{ardila2020commonvoice}. We draw one validated clip
  per speaker who reports female or male, with a fixed seed: \vCvSampled{} speakers, of whom
  \vCvSpk{} were scored; the other clips have no audio left after silence trimming.
  \vCvMaleShare{} of the speakers are male. The median duration is
  \vCvDurMedian\,s of read speech, and \vCvLowQuality{} of clips fail our quality gate (they are
  scored all the same). Gender in Common Voice is self-reported, so a disagreement with the model
  is not always a model error. Common Voice reports age in decades. Decades cut across our buckets, so
  age here is only described, not scored. We report adults (the twenties and older,
  \vCvAdultN{} speakers) and teens (\vCvTeenN) separately; the other speakers give no age.
\end{itemize}
The ancillary files of this report (\texttt{anc/}) hold the VoxCeleb clip lists (public
VoxCeleb2 identifiers: speaker, video, utterance) and the selection script with its seed. Common
Voice may not be re-shared, so its list is not included: the script draws it again from the corpus
and checks it against the SHA-256 given in the files.

\begin{table}[t]
\centering\footnotesize
\caption{Gender on public corpora, production model (int8 encoder, v1.0.1 calibration). Balanced
accuracy and recalls at $\text{\pmale} \ge 0.5$ (no zone); ``in zone'': share in the ambiguous
zone $(\tauf, \taum)$. 95\% intervals: bootstrap by speaker, for VoxCeleb per speaker and for
Common Voice, where one clip per speaker makes it a bootstrap by clip. Common Voice: \vCvSpk{}
of the \vCvSampled{} sampled clips were scored (the rest have no audio after trimming); adults
are the twenties and older, teens are a separate row (the decade includes speakers under 18), and
\vCvNoAge{} speakers give no age.}
\label{tab:extgender}
\scriptsize\setlength{\tabcolsep}{2.5pt}
\begin{tabular}{lrllrrr}
\toprule
set & $n$ & ROC-AUC & balanced acc. & recall F & recall M & in zone \\
\midrule
VoxCeleb Enriched, per utterance & \vVoxGenderUtt & \vVoxGenUttAuc & \vVoxGenUttBacc & \vVoxGenUttRecF & \vVoxGenUttRecM & \vVoxGenUttZone \\
VoxCeleb Enriched, per speaker & \vVoxGenderSpk & \vVoxGenSpkAuc & \vVoxGenSpkBacc~\vVoxGenSpkBaccCi & \vVoxGenSpkRecF & \vVoxGenSpkRecM & \vVoxGenSpkZone \\
\midrule
Common Voice 28.0 en, adults & \vCvAdultN & \vCvAdultAuc~\vCvAdultAucCi & \vCvAdultBal~\vCvAdultBalCi & \vCvAdultRecallF & \vCvAdultRecallM & \vCvAdultZone \\
Common Voice 28.0 en, \emph{teens} & \vCvTeenN & \vCvTeenAuc~\vCvTeenAucCi & \vCvTeenBal~\vCvTeenBalCi & \vCvTeenRecallF & \vCvTeenRecallM & \vCvTeenZone \\
\bottomrule
\end{tabular}
\end{table}

\paragraph{Gender.} Table~\ref{tab:extgender} gives both corpora. On VoxCeleb the balanced accuracy is \vVoxGenUttBacc{} per
utterance, the unit our service answers for; averaging a speaker's utterances raises it to
\vVoxGenSpkBacc. On adult Common Voice speakers, of whom \vCvMaleShare{} are male across the
sample, the balanced accuracy is \vCvAdultBal. On both corpora female voices are recognised
slightly less well than male ones: recall \vCvAdultRecallF{} against \vCvAdultRecallM{} on adult
Common Voice speakers and \vVoxGenUttRecF{} against \vVoxGenUttRecM{} per VoxCeleb utterance.
The ambiguous zone takes \vCvAdultZone{} of adult Common Voice clips and
\vVoxGenUttZone{} of VoxCeleb utterances, about as much as on our own test fold
(Table~\ref{tab:gender}). The int8 encoder changes the Common Voice AUC by
\vCvIntFpDeltaAuc{} against fp32.

\paragraph{Teens.} The one weak group is the Common Voice decade \emph{teens}, reported in its
own row: \vCvTeensM{} of its \vCvTeens{} speakers report male, and the model hears
\vCvTeensRecM{} \vCvTeensRecMCi{} of them as male. The other voices go to the female side. Female teens are
recognised at \vCvTeensRecF. The decade includes speakers younger than 18, whom the app does
not serve and the training data do not contain; some of their voices may not have changed yet,
which we cannot check. From the twenties to the sixties the balanced accuracy is \vCvAdultBaccMin--\vCvAdultBaccMax{}
in every decade.

\begin{table}[t]
\centering\footnotesize
\caption{Age on the VoxCeleb Enriched age test (\vVoxAgeSpk{} speakers aged 18 or older; ages
estimated, mapped to our buckets), by calibration and graph. v1.0.0: the calibration of
Section~\ref{sec:method}; v1.0.1: with the threshold shift of Section~\ref{sec:shift}; the
production model is int8 with v1.0.1. Per speaker: probabilities averaged over a speaker's
utterances. ``25--34'': share of speakers the model puts in 25--34, against \vVoxAgeTrueB{} in the
labels. MAE in buckets. Exact and QWK are the main metrics, within-1 is auxiliary; the constant
is 35--44, the majority bucket of our training fold.}
\label{tab:extage}
\scriptsize\setlength{\tabcolsep}{3pt}
\begin{tabular}{llllllllll}
\toprule
& & \multicolumn{5}{c}{per speaker} & \multicolumn{3}{c}{per utterance} \\
\cmidrule(lr){3-7}\cmidrule(lr){8-10}
calibration & graph & exact & QWK & within-1 & MAE & 25--34 & exact & QWK & within-1 \\
\midrule
v1.0.0 & int8 & \vVoxAgeIntOldSpkExact & \vVoxIntOldSpkQwk & \vVoxAgeIntOldSpkWone & \vVoxAgeIntOldSpkMae & \vVoxAgeIntOldSpkPredB & \vVoxAgeIntOldUttExact & \vVoxIntOldUttQwk & \vVoxAgeIntOldUttWone \\
v1.0.0 & fp32 & \vVoxAgeFpOldSpkExact & \vVoxFpOldSpkQwk & \vVoxAgeFpOldSpkWone & \vVoxAgeFpOldSpkMae & \vVoxAgeFpOldSpkPredB & \vVoxAgeFpOldUttExact & \vVoxFpOldUttQwk & \vVoxAgeFpOldUttWone \\
v1.0.1 (production) & int8 & \vVoxAgeIntNewSpkExact & \vVoxIntNewSpkQwk & \vVoxAgeIntNewSpkWone & \vVoxAgeIntNewSpkMae & \vVoxAgeIntNewSpkPredB & \vVoxAgeIntNewUttExact & \vVoxIntNewUttQwk & \vVoxAgeIntNewUttWone \\
v1.0.1 & fp32 & \vVoxAgeFpNewSpkExact & \vVoxFpNewSpkQwk & \vVoxAgeFpNewSpkWone & \vVoxAgeFpNewSpkMae & \vVoxAgeFpNewSpkPredB & \vVoxAgeFpNewUttExact & \vVoxFpNewUttQwk & \vVoxAgeFpNewUttWone \\
\midrule
\multicolumn{2}{l}{constant 35--44} & \vVoxConstSpkExact & 0 & \vVoxConstSpkWone & & & \vVoxConstUttExact & 0 & \vVoxConstUttWone \\
\bottomrule
\end{tabular}
\end{table}

\paragraph{Age on VoxCeleb.} With the production model, age is exact for
\vVoxAgeIntNewSpkExact{} of speakers with a QWK of \vVoxIntNewSpkQwk; it is within one bucket for
\vVoxAgeIntNewSpkWone, where the constant 35--44 already reaches \vVoxConstSpkWone, and the MAE
is \vVoxAgeIntNewSpkMae{} buckets (Table~\ref{tab:extage}). The production model reaches
\vEsEightNewExact{} exact and a QWK of \vEsEightNewQwk{} against self-report on our own test fold
(Table~\ref{tab:shift}). The labels here are estimated ages of public figures rather than survey
answers. Exact accuracy per speaker (\vVoxAgeIntNewSpkExact) is below the per-utterance figure
(\vVoxAgeIntNewUttExact) because the latter weights speakers by their number of utterances, and
the model is more accurate on speakers with many: per speaker, exact accuracy is
\vVoxSpkExactBig{} for speakers with at least the median number of utterances and
\vVoxSpkExactSmall{} for the rest. Counting each speaker once, the mean per-utterance exact
accuracy is \vVoxSpkMeanUttExact.
The model under-predicts 45+: \vVoxAgeIntNewSpkPredD{} of speakers, against \vVoxAgeTrueD{} in
the labels. The misses go to 35--44. The int8 and fp32 graphs agree on the bucket of
\vVoxAgeIntFpAgree{} of utterances. By QWK the int8 graph is below fp32 per speaker with both
calibrations (\vVoxIntOldSpkQwk{} against \vVoxFpOldSpkQwk{} with v1.0.0, \vVoxIntNewSpkQwk{}
against \vVoxFpNewSpkQwk{} with v1.0.1); per utterance it is below with v1.0.0
(\vVoxIntOldUttQwk{} against \vVoxFpOldUttQwk) and level with v1.0.1 (\vVoxIntNewUttQwk{}
against \vVoxFpNewUttQwk). Quantisation thus costs age accuracy here as on the test fold
(Section~\ref{sec:deploy}), and we report both graphs.

\begin{table}[t]
\centering\footnotesize
\caption{Common Voice 28.0 en: the model's age bucket by the speaker's self-reported decade
(production model, one clip per speaker). Counts, with the share of the row in parentheses.
Decades cut across our buckets, so this is a description, not a metric; \emph{teens} include
speakers under 18.}
\label{tab:cvdecade}
\setlength{\tabcolsep}{4pt}
\begin{tabular}{lrrrrr}
\toprule
decade & $n$ & \vBucketA & \vBucketB & \vBucketC & \vBucketD \\
\midrule
\vCvDecadeTable
\bottomrule
\end{tabular}
\end{table}

\paragraph{Age on Common Voice.} Table~\ref{tab:cvdecade} is monotone: every older decade moves
mass to an older bucket. From the fifties on, most answers are 45+. Young readers are heard
older than they report. Most speakers in their twenties get 25--34 or 35--44, and teens are split
between 18--24 and 25--34. Reading each decade as an age range, \vCvIncompatible{} of the answers
in Table~\ref{tab:cvdecade} fall in a bucket that cannot contain the reported decade:
\vCvOlder{} older and \vCvYounger{} younger. We did not test the cause. Candidates are the domain (short read
sentences, crowd-sourced headsets) and a calibration fitted to our survey. The int8 encoder
answers older than fp32 here as well. The two agree on \vCvIntFpAgeAgree{} of buckets (see
\emph{Quantisation} in Section~\ref{sec:limits}).

\paragraph{Comparison with Vox-Profile.} Vox-Profile~\cite{feng2025voxprofile} benchmarks speaker
traits with speech foundation models. In its Table~3, a frozen WavLM-Large backbone with task
heads reaches a sex
accuracy of \vVoxProfileSexAcc{} (F1 \vVoxProfileSexFone) and an age accuracy of
\vVoxProfileAgeAcc{} (F1 \vVoxProfileAgeFone). The age score is over three groups (18--30,
30--60, 60+). Both scores are per utterance and averaged over three test sets: TIMIT, VoxCeleb
and Common Voice. Their Common Voice split comes from CommonAccent; we could not verify that
it is speaker-disjoint. Our numbers use other splits, other metrics and no average over corpora,
so they are not a head-to-head comparison. On gender our model is
comparable---\vVoxGenUttBacc{} balanced accuracy per utterance on VoxCeleb and \vCvAdultBal{}
on adult Common Voice speakers. It has \vParamRatio$\times$ fewer parameters (\vOurParamsM\,M against
\vVoxProfileParamsM\,M for their public checkpoint) and runs on CPU. Our age buckets do not
match their groups, so age is not compared.

\subsection{Threshold shift in production}\label{sec:shift}

\paragraph{Method.} The first version ended with a proposal. On production traffic the model
answered 45+ more often than the survey of the same users (Section~\ref{sec:shadow}). We would
shift the CORAL thresholds to the survey distribution of production traffic and check the shift
on held-out weeks. The shift adds a bias $b_k$ to each of the three calibrated threshold logits,
$P(\text{age} > k) = \sigma(z_k / T_a + b_k)$. The prior correction and the argmax follow
unchanged. Weights, graph and temperature are not touched, and nothing is retrained. We fit $b$
on the first two weeks of production traffic (2026-11-23 to 2026-12-06, the shadow day of
2026-11-23 included): \vFitRec{} recordings of
\vFitUsers{} users with a survey age. %
The fit minimises the total-variation distance between the model's bucket
distribution and the survey distribution of the same recordings, by grid search with monotone
thresholds. The distance drops from \vFitTvBefore{} to \vFitTvAfter, at
$b$~=~(\vShiftOne, \vShiftTwo, \vShiftThree). The large negative $b_2$ and $b_3$ lower the
probability of the two upper steps, so mass moves one bucket down: from 35--44 to 25--34 and from
45+ to 35--44. The
calibration with this shift was released as v1.0.1.

\begin{table}[t]
\centering\footnotesize
\caption{Age of the production model (int8 encoder) before (v1.0.0) and after (v1.0.1) the
threshold shift; survey or listeners are the reference. Every row is the int8 graph: production
rows are the service's own answers, \texttt{eval\_self} and gold rows a pass of the production
bundle over these sets (Section~\ref{sec:results} reports the fp32 graph). Held-out week:
2026-12-07 to 2026-12-15, users without a recording in the fitting weeks, v1.0.0 answers with the
shift applied offline. Live: 2026-12-17 11:47 UTC (switch to v1.0.1) to 2026-12-28 00:00 UTC, users
whose first recording came after the switch. The two production cohorts are different users.
\texttt{eval\_self}: all \vEsEightRecords{} test recordings for which an fp32 prediction exists,
\vEsEightNewN{} of them with an age label. Gold: the 275
determined recordings. VoxCeleb: per speaker. ``45+'': share of answers in 45+, with the
reference share in the last column. The constant 35--44 is the majority bucket of the training
fold.}
\label{tab:shift}
\footnotesize\setlength{\tabcolsep}{3.5pt}
\begin{tabular}{llrllll}
\toprule
set & predictor & $n$ & exact & QWK & within-1 & 45+ \\
\midrule
held-out week, new users & v1.0.0 & \vWThreeRec & \vWThreeBeforeExact & \vWThreeBeforeQwk & \vWThreeBeforeWone & \vWThreeBeforeFortyFive \\
\quad survey 45+: \vWThreeSurveyFortyFive & v1.0.1 & & \vWThreeAfterExact & \vWThreeAfterQwk & \vWThreeAfterWone & \vWThreeAfterFortyFive \\
& constant 35--44 & & \vConstWThreeExact & 0 & \vConstWThreeWone & 0 \\
\midrule
live, new users & v1.0.1 & \vLiveRec & \vLiveExact & \vLiveQwk & \vLiveWone & \vLiveFortyFive \\
\quad survey 45+: \vLiveSurveyFortyFive & constant 35--44 & & \vConstLiveExact & 0 & \vConstLiveWone & 0 \\
\midrule
\texttt{eval\_self} & v1.0.0 & \vEsEightNewN & \vEsEightOldExact & \vEsEightOldQwk & \vEsEightOldWone & \vEsEightOldFortyFive \\
\quad survey 45+: \vEsEightSurveyFortyFive & v1.0.1 & & \vEsEightNewExact & \vEsEightNewQwk & \vEsEightNewWone & \vEsEightNewFortyFive \\
& constant 35--44 & & \vConstEsEightExact & 0 & \vConstEsEightWone & 0 \\
\midrule
gold (listeners) & v1.0.0 & \vGoldEightNewN & \vGoldEightOldExact & \vGoldEightOldQwk & \vGoldEightOldWone & \vGoldEightOldFortyFive \\
\quad listeners 45+: \vGoldListenersFortyFive & v1.0.1 & & \vGoldEightNewExact & \vGoldEightNewQwk & \vGoldEightNewWone & \vGoldEightNewFortyFive \\
& self-report & & \vGoldSurveyExact & \vTeightGoldSurveyQwk & \vGoldSurveyWone & \vGoldSurveyFortyFive \\
& constant 35--44 & & \vConstGoldExact & 0 & \vConstGoldWone & 0 \\
\midrule
VoxCeleb age, per speaker & v1.0.0 & \vVoxAgeSpk & \vVoxAgeIntOldSpkExact & \vVoxIntOldSpkQwk & \vVoxAgeIntOldSpkWone & \vVoxAgeIntOldSpkPredDf \\
\quad labels 45+: \vVoxAgeTrueDf & v1.0.1 & & \vVoxAgeIntNewSpkExact & \vVoxIntNewSpkQwk & \vVoxAgeIntNewSpkWone & \vVoxAgeIntNewSpkPredDf \\
& constant 35--44 & & \vConstVoxExact & 0 & \vConstVoxWone & 0 \\
\bottomrule
\end{tabular}
\end{table}

\paragraph{Held-out week.} On the third week, among the \vWThreeRec{} recordings of
\vWThreeUsers{} users who had no recording in the fitting weeks, the gap in 45+ between model
and survey goes from \vWThreeBeforeGap{} to \vWThreeAfterGap{} (Table~\ref{tab:shift}).
Within-one accuracy rises from \vWThreeBeforeWone{} to \vWThreeAfterWone. The 25--34 share
rises from \vWThreeBeforeTwentyFive{} to \vWThreeAfterTwentyFive, against \vWThreeSurveyTwentyFive{}
in the survey.

\paragraph{Live.} v1.0.1 has served users since the switch, 2026-12-17 11:47 UTC. Over
\vLiveDays{} days, users whose first recording came after the switch made \vLiveRec{} recordings
with a survey age (\vLiveUsers{} users). Over the four buckets the model answers \vLivePredA{} /
\vLivePredB{} / \vLivePredC{} / \vLivePredtop{} against \vLiveSurveyA{} / \vLiveSurveyB{} /
\vLiveSurveyC{} / \vLiveSurveytop{} in the survey, a total-variation distance of \vLiveTv{}
(held-out week, new users: \vWThreeBeforeTv{} under v1.0.0 and \vWThreeAfterTv{} with the shift
applied offline). The 45+ gap closed: \vLiveGap{} (model minus survey, bootstrap by user).
Within-one accuracy is \vLiveWone{} and the QWK \vLiveQwk, and exact accuracy is \vLiveExact{}
against \vWThreeBeforeExact{} for the new users of the held-out week under v1.0.0. These are different users, so the exact
figures describe the two periods and are not a paired effect. On voice tests, the bulk of new
users' recordings (\vLiveVoiceRec), the gap is \vLiveVoiceGap. Onboarding and the age test are
smaller and noisier (\vLiveOnbGap{} on \vLiveOnbRec{} and \vLiveAgeTestGap{} on
\vLiveAgeTestRec{} recordings). Part of the age-test difference is a change in the cohort's own
survey answers: 45+ is \vAgeTestLiveSurveyFortyFive{} of the survey answers of live age-test
recordings against \vAgeTestWThreeSurveyFortyFive{} in the held-out week, while the model
answers 45+ for \vAgeTestLiveModelFortyFive. Another part may be the language mix of
Section~\ref{sec:languages}; both slices will be re-checked on a later window.

\paragraph{Off-traffic sets.} With the production graph, the shift changes exact accuracy on
the test fold (\texttt{eval\_self}) by \vEsEightDeltaExact{} and within-one accuracy by
\vEsEightDeltaWone{} (paired bootstrap by user). The 25--34 share moves from
\vEsEightOldTwentyFive{} to \vEsEightNewTwentyFive{} against \vEsEightSurveyTwentyFive{} in the
survey, and 45+ from \vEsEightOldFortyFive{} to \vEsEightNewFortyFive{} against
\vEsEightSurveyFortyFive; the total-variation distance to the survey drops from
\vEsEightOldTv{} to \vEsEightNewTv. On gold, against the listeners, 45+ falls from
\vGoldEightOldFortyFive{} to \vGoldEightNewFortyFive{} (listeners: \vGoldListenersFortyFive),
and the total-variation distance to the listeners' distribution drops from \vGoldEightOldTv{} to
\vGoldEightNewTv. Exact accuracy changes by \vGoldEightDeltaExact, an interval that covers
zero, and within-one accuracy by \vGoldEightDeltaWone, which does not.
Table~\ref{tab:goldfour} gives all four combinations of graph and calibration on gold. The sign
of the shift's effect on exact accuracy depends on the graph: it lowers exact accuracy on the fp32
graph (\vGFourFpOldExact{} to \vGFourFpNewExact) and raises it on the int8 graph
(\vGFourIntOldExact{} to \vGFourIntNewExact). The two graphs put \vParityDisagree{} of test and
gold recordings in different buckets (Section~\ref{sec:limits}), and on \vGoldN{} voices a change
of this size is noise. Against self-report the four variants give McNemar $p$ from
\vGFourIntNewP{} to \vGFourFpNewP. The production model's $p = \vGFourIntNewP$ is the lowest of
the four we looked at, so we do not claim that it beats self-report on age.

\begin{table}[t]
\centering\footnotesize
\caption{Age on gold against the listeners ($n = \vGoldN$), for the four combinations of graph and
calibration. ``Right'': voices on which the bucket matches the listeners; $p$: exact McNemar test
of the model against self-report on the same voices. The production model is int8 with v1.0.1;
Section~\ref{sec:results} reports fp32 with v1.0.0.}
\label{tab:goldfour}
\begin{tabular}{llrrrrr}
\toprule
graph & calibration & exact & QWK & within-1 & right & $p$ \\
\midrule
fp32 & v1.0.0 & \vGFourFpOldExact & \vGFourFpOldQwk & \vGFourFpOldWone & \vGFourFpOldK & \vGFourFpOldP \\
int8 & v1.0.0 & \vGFourIntOldExact & \vGFourIntOldQwk & \vGFourIntOldWone & \vGFourIntOldK & \vGFourIntOldP \\
fp32 & v1.0.1 & \vGFourFpNewExact & \vGFourFpNewQwk & \vGFourFpNewWone & \vGFourFpNewK & \vGFourFpNewP \\
int8 & v1.0.1 (production) & \vGFourIntNewExact & \vGFourIntNewQwk & \vGFourIntNewWone & \vGFourIntNewK & \vGFourIntNewP \\
\midrule
self-report & & \vGoldSurveyExact & \vTeightGoldSurveyQwk & \vGoldSurveyWone & \vGoldEightAgeSurveyK & \\
\bottomrule
\end{tabular}
\end{table}
On VoxCeleb, where the labels are estimated ages rather than survey answers, the shift moves the 25--34 share of speakers from
\vVoxAgeIntOldSpkPredB{} to \vVoxAgeIntNewSpkPredB{} (labels: \vVoxAgeTrueB). Within-one accuracy
rises from \vVoxAgeIntOldSpkWone{} to \vVoxAgeIntNewSpkWone, and exact from
\vVoxAgeIntOldSpkExact{} to \vVoxAgeIntNewSpkExact{} (Table~\ref{tab:extage}).

\paragraph{What the shift does.} The shift was fitted on production survey answers. It brings the
bucket distribution closer to three references that took no part in the fit and differ in kind:
the test fold (survey), gold (listeners) and VoxCeleb (estimated age). In all three it does so the
same way, by restoring 25--34, which the unshifted model rarely said. Exact accuracy rises on the
test fold (\vEsEightDeltaExact) and on VoxCeleb (\vVoxAgeIntOldSpkExact{} to
\vVoxAgeIntNewSpkExact{} per speaker); on gold its sign depends on the graph
(Table~\ref{tab:goldfour}). Within-one accuracy rises on all three. We therefore read it as a repair of the threshold
between the middle buckets, which the model already placed too high on its own test fold, where it
under-predicted 25--34 (Section~\ref{sec:results}). Quantisation adds to the same excess: on the
test fold without the shift the int8 graph answers 45+ for \vEsEightOldFortyFive{} of the
recordings against \vEsFpSameFortyFive{} for the fp32 graph on the same recordings and
\vEsEightSurveyFortyFive{} in the survey, so quantisation accounts for \vQuantShareOfExcess{} of
the excess of 45+ over the survey, and the shift compensates for it as well. We do not read it as an adaptation to the app's audience: the
audience itself is older than the training population, and the shift does not model that.

\subsection{Languages}\label{sec:languages}

\paragraph{Language identification.} The app is used in many languages, and the gold listeners
speak few of them (Section~\ref{sec:limits}). We detect the spoken language from the first 10\,s
of each recording with Whisper-tiny, as for the text check of Section~\ref{sec:results}. We do
this on the test fold and on production traffic. As a sanity check of the detector, on the
\vLidCvClips{} Common Voice English clips of Section~\ref{sec:public} with at least 1\,s of
speech it returns English for \vLidCvEn{}.

\paragraph{Test fold.} On the \vTfAllRec{} test recordings (\vTfAllUsers{} users), English is
\vTfEnRec{} recordings and Russian \vTfRuRec{}. Russian speakers are \vTfRuUserShare{} of test
users, and as the folds are split at random by user, the training fold has the same mix. Age
within-one is \vTfEnWone{} for English and \vTfRuWone{} for Russian. The mean signed error in
buckets (model minus survey) is \vTfEnBias{} for English and \vTfRuBias{} for Russian. Before the
shift, then, the model answered older than the survey for English speakers but not for Russian
ones.

\begin{table}[t]
\centering\footnotesize
\caption{Production traffic under v1.0.1 by detected language, 2026-12-17 11:47 UTC to
2026-12-28 00:00 UTC: all \vProdLangRec{} recordings whose user has a survey age, languages with
at least 100 recordings. ``45+ gap'': model share of 45+ minus survey share, 95\% bootstrap by
user. ``survey 45+'': share of 45+ in the survey; ``45+ kept'': $P(\text{model} = 45{+} \mid
\text{survey} = 45{+})$. A user whose recordings are detected in several languages is counted in
each row, so the users of the language rows sum to \vPlUsersSum{} against \vPlAllUsers{} in all.
Duration: median after trimming, seconds.}
\label{tab:lang}
\scriptsize\setlength{\tabcolsep}{3pt}
\begin{tabular}{lrrlllllr}
\toprule
language & recordings & users & 45+ gap & survey 45+ & 45+ kept & within-1 & exact & duration \\
\midrule
all & \vPlAllRec & \vPlAllUsers & \vPlAllGap & \vPlAllSurveyFortyFive & \vPlAllRecallFortyFive & \vPlAllWone & \vPlAllExact & \\
English & \vPlEnRec & \vPlEnUsers & \vPlEnGap & \vPlEnSurveyFortyFive & \vPlEnRecallFortyFive & \vPlEnWone & \vPlEnExact & \vPlEnDur \\
Russian & \vPlRuRec & \vPlRuUsers & \vPlRuGap & \vPlRuSurveyFortyFive & \vPlRuRecallFortyFive & \vPlRuWone & \vPlRuExact & \vPlRuDur \\
Spanish & \vPlEsRec & \vPlEsUsers & \vPlEsGap & \vPlEsSurveyFortyFive & \vPlEsRecallFortyFive & \vPlEsWone & \vPlEsExact & \vPlEsDur \\
French & \vPlFrRec & \vPlFrUsers & \vPlFrGap & \vPlFrSurveyFortyFive & \vPlFrRecallFortyFive & \vPlFrWone & \vPlFrExact & \vPlFrDur \\
Ukrainian & \vPlUkRec & \vPlUkUsers & \vPlUkGap & \vPlUkSurveyFortyFive & \vPlUkRecallFortyFive & \vPlUkWone & \vPlUkExact & \vPlUkDur \\
Italian & \vPlItRec & \vPlItUsers & \vPlItGap & \vPlItSurveyFortyFive & \vPlItRecallFortyFive & \vPlItWone & \vPlItExact & \vPlItDur \\
German & \vPlDeRec & \vPlDeUsers & \vPlDeGap & \vPlDeSurveyFortyFive & \vPlDeRecallFortyFive & \vPlDeWone & \vPlDeExact & \vPlDeDur \\
Malay & \vPlMsRec & \vPlMsUsers & \vPlMsGap & \vPlMsSurveyFortyFive & \vPlMsRecallFortyFive & \vPlMsWone & \vPlMsExact & \vPlMsDur \\
other & \vPlOtherRec & \vPlOtherUsers & \vPlOtherGap & \vPlOtherSurveyFortyFive & \vPlOtherRecallFortyFive & \vPlOtherWone & \vPlOtherExact & \vPlOtherDur \\
\bottomrule
\end{tabular}
\end{table}

\paragraph{Production.} On production traffic under v1.0.1, Russian speech is heard younger than
the survey says (Table~\ref{tab:lang}). Over \vPlRuRec{} recordings of \vPlRuUsers{} users, the
model's share of 45+ is below the survey's by a gap of \vPlRuGap{} (model minus survey). The survey
composition does not explain it: 45+ is \vPlRuSurveyFortyFive{} of the survey answers in Russian
and \vPlEnSurveyFortyFive{} in English, but among recordings whose survey says 45+ the model keeps
45+ for \vPlRuRecallFortyFive{} in Russian against \vPlEnRecallFortyFive{} in English. English is on
target (\vPlEnGap). Ukrainian goes the same way as Russian (\vPlUkGap{} on \vPlUkRec{} recordings
of \vPlUkUsers{} users); with so few users it is an observation. Within one bucket
Russian is still at \vPlRuWone: the misses go to 35--44, not further. Duration does not explain
the difference: the median is between \vPlDurMin{} and \vPlDurMax\,s in every language. Russian speakers are
\vSampleRuShare{} of production users (a random sample of \vSampleUsers{} users, one recording
each) against \vTfRuUserShare{} in the training population.

\paragraph{Reading.} This is a known limitation of the current model, and we report it as such.
Our hypothesis is that the training mix is the cause: Russian is a small share of training, the
shift was fitted on mostly English traffic, and the error predates the shift. We have not tested
the hypothesis. The planned fix is in training rather than in calibration: a sampler that also
balances languages, in the next model version. Italian goes the other way (\vPlItGap{} on
\vPlItRec{} recordings, \vPlItUsers{} users); like Ukrainian, it is an observation.

\section{Deployment}\label{sec:deploy}

\paragraph{Model export.} The end-to-end model is exported to ONNX (waveform in; gender logit, age logits
and embedding out); on 100 recordings the largest absolute difference from PyTorch over all
outputs is $3.05\cdot10^{-5}$. The encoder's matrix multiplications are quantised to int8
(dynamic, per channel) and the head stays in fp32. On a 3{,}000-recording sample the int8 graph
changes the gender AUC by $+0.00005$ and age within-one accuracy by $-0.003$, inside the accepted
drop of 0.005. %
On the whole test fold the loss is larger. On all \vEsEightNewN{} \texttt{eval\_self}
recordings with an age label, the int8 graph without the shift changes within-one accuracy by
\vEsQuantDeltaWone{} (\vEsFpSameWoneFour{} to \vEsEightOldWoneFour) and exact accuracy by
\vEsQuantDeltaExact{} (\vEsFpSameExactFour{} to \vEsEightOldExactFour). This is more than the accepted
0.005, which was checked on the 3{,}000-recording sample only. With the threshold shift of
calibration v1.0.1 (Section~\ref{sec:shift}) the production model reaches \vEsEightNewExact{}
exact and \vEsEightNewWone{} within one. %
The int8 graph is 128\,MB against 383\,MB in fp32. On two pinned vCPUs of an x86 server, a
15\,s recording takes 1.92\,s with int8 against 2.51\,s in fp32 (p50), and a single process with
two threads serves 0.52 recordings per second against 0.40; other process/thread splits give
0.49--0.52. %
Pre-processing (decode, trim, quality, crop) takes 53\,ms (p50). %

\begin{table}[t]
\centering\small
\caption{Production service on a serverless container platform: 2-vCPU tasks (4\,GB) with the
int8 encoder, Poisson load of real recordings through the public endpoint.}
\label{tab:deploy}
\begin{tabular}{lrrr}
\toprule
configuration & offered load & answered, rec/s & latency p50 / p95 \\
\midrule
one task & 0.35 rec/s offered & 0.332 & 4.0 / 8.0\,s \\ %
three tasks (fixed) & 1 rec/s offered & 0.950 & 3.0 / 6.5\,s \\ %
autoscaling from one task, CPU target & 1 rec/s step & 0.763 & 4.4 / 8.8\,s \\ %
autoscaling, request-count + CPU targets & 1 rec/s step & 0.911 & 2.6 / 5.4\,s \\ %
\bottomrule
\end{tabular}
\end{table}

\paragraph{Service.} A stateless HTTP service loads the model bundle at start-up, fetches the
recording from object storage by key, and returns the gender label, \pmale{} and a display
recommendation, the age bucket, its range and the four probabilities, the quality measures and
the model version. It stores no audio and keeps no probabilities or recording keys in its logs; it
does not receive the user's survey answers, so any comparison with self-report happens in the
caller and is off by default. %
The service is sized for a p95 request latency of at most 10\,s per recording under load on a
2-vCPU task. %
On the production platform (Table~\ref{tab:deploy}) one task holds 0.33 recordings per second
with a p95 latency of 8.0\,s, and three tasks hold 0.95 recordings per second; the expected load
is about 0.2 recordings per second. %
A step from idle to five times that load sheds requests (HTTP 503, retried by the client) until
autoscaling catches up: 0.242 of requests with a CPU target, 0.094 after adding a request-count
target, which reaches the needed capacity 5\,min 51\,s after the step. %
Switching the model bundle twice under continuous health probing gave 1{,}696 responses and no
failure. %

\paragraph{Integration.} The app's backend first called the service in \emph{shadow mode}:
users kept receiving the existing answers, and every ten minutes a background job sent recent
recordings to the service and stored its answer next to what the user received, successes and
errors alike. Calls that fail while the service is unavailable are retried later and given up
after five attempts within 24\,h; the request id sent to the service is random, so the service's
logs cannot be joined with users. %
From 2026-11-24 the backend shows the model's answer to the user. %
The backend records the request latency (Section~\ref{sec:shadow}), not the time from upload to
answer.

\section{Limitations and ethics}\label{sec:limits}

\paragraph{A small, in-house gold set.} The perceptual reference is 300 recordings rated by three
listeners from the company, one of whom is the author. Intervals on gold are wide (e.g.\ gender
accuracy \ciGoldModelGender{} on the 290 unambiguous voices), only ten voices are ambiguous, and three listeners from one
organisation do not represent the population of potential listeners: two are men, all are
25--44, and only one is a native speaker of English, while the recordings come in many languages.
Perception by older or younger listeners, by more women, or by native speakers of the recordings'
languages may differ. The author's ratings were collected blind, but the author also
designed the model. The other two listeners agree with each other slightly more than with the
author (gender 0.983 against 0.947 and 0.957; exact age bucket 0.675 against 0.602 and 0.627;
Table~\ref{tab:pairs}), but the intervals overlap. On gender, two listeners agree against the
third on \vListenTwoOne{} recordings, and the author is the third on \vListenAuthorOdd{} of them
($p = \vListenAuthorP$ against equal chances, one-sided binomial). The majority label does not
depend on the author for \vListenNoAuthor{} of the \vListenN{} recordings, on which the other two
agree.

\paragraph{No reproducibility.} The recordings are private user data and cannot be shared; the
code and model are proprietary. We therefore report the protocol, the aggregates and the failure
modes in enough detail to be re-implemented on other data. The public-corpus results of
Section~\ref{sec:public} are the exception: with the protocol, the VoxCeleb clip lists and
the selection script that redraws the Common Voice list and checks its SHA-256 (ancillary files),
they can be re-run with another model; our model is not released. The rest cannot be reproduced
independently.

\paragraph{Self-selection.} The users are people who chose to train their voice. Some of them are
working towards a different perceived gender or age, which is the reason the product exists and
also a reason why the population, its recording conditions and its gap between self-report and
perception differ from general speech corpora. Results may not transfer to other populations,
languages or microphones; Section~\ref{sec:public} is a first check on two public corpora.

\paragraph{Russian speech.} The model hears Russian speech as younger than its speakers report.
On production traffic the gap between its share of 45+ and the survey's is \vPlRuGap{} for
Russian; Ukrainian, with \vPlUkUsers{} users, goes the same way (Section~\ref{sec:languages}). Russian speakers
are a larger share of production users than of the training population (\vSampleRuShare{}
against \vTfRuUserShare). The threshold shift does not correct this, and the gold listeners, of
whom one is a native speaker of English, cannot check it perceptually.

\paragraph{Quantisation.} The int8 encoder that runs in production and the fp32 graph agree on
the age bucket of only \vParityAgree{} of \vParityRec{} test and gold recordings
(\vParityAgreeShift{} with the v1.0.1 shift). The int8 graph answers older: \vParityIntFortyFive{}
against \vParityFpFortyFive{} recordings in 45+ without the shift, and \vParityIntFortyFiveShift{}
against \vParityFpFortyFiveShift{} with it. Gender barely changes: on the test fold the AUC
moves by \vEsAucDelta{} (\vEsFpAucFive{} to \vEsEightAucFive), and the label shown (female, male or
ambiguous) is the same as with fp32 for \vEsGenderAgree{} of \vEsGenderAgreeN{} recordings. On
the whole test fold the
int8 graph answers 45+ for \vEsEightOldFortyFive{} of recordings without the shift against
\vEsFpSameFortyFive{} for fp32 (Section~\ref{sec:shift}). The accepted drop of
Section~\ref{sec:deploy} was set on aggregate accuracy, which hides this per-recording
disagreement, and on the whole test fold even the aggregate loss exceeds it. The public corpora show the same pattern (Section~\ref{sec:public}).

\paragraph{Perceived age is a noisy target.} Listeners agree on the exact age bucket only 0.60--0.68
of the time, and Krippendorff's $\alpha$ is 0.723. Age in this version is therefore trained and
evaluated against self-report, and the comparison with listeners is an observation. Every age
claim is about buckets, never years, and the product shows a range.

\paragraph{Other limitations.} Stage-1 runs use one seed; the legacy age baseline covers a biased
sample; the detector answers only part of the data and stopped in the voice test after March
2026; age depends weakly on the choice of exercise (2 of 38 cells); the ambiguous zone, fitted
on 290 unambiguous voices, catches only 2 of 10 ambiguous ones; and the gold set, enriched with
disagreements, was also used to choose the set-up and the thresholds.

\paragraph{Ethics of inferring gender from voice.} Automatic gender recognition can misgender
people and encode a binary view of gender~\cite{keyes2018misgendering,hamidi2018gender}. We take
the following positions. (i) The output is framed as \emph{perceived as}---``your voice is
perceived as\dots''---and never as the user's gender or age; outputs are named
\texttt{gender\_perceived} and \texttt{age\_perceived} throughout. (ii) \emph{Ambiguous} is a full
answer, not an error, with thresholds set on listeners rather than on self-report. (iii) The result
is an attribute of a recording, not of a person: it is stored with the recording and can change
from one recording to the next. (iv) The product does not compare the result with the user's
self-report by default; the service never receives self-report, and a comparison is a
separate, opt-in product decision. (v) The output is not used for targeting, advertising,
moderation or identity checks, and the user can hide it. These positions reduce but do not remove
the risk: a binary female/male scale with a narrow middle zone remains a simplification of how
voices are heard.

\section{Conclusion}\label{sec:conclusion}

Self-reported gender and age are useful but imperfect proxies for how a voice is perceived. On
886k recordings of a voice-training app, an end-to-end WavLM-Base+ model trained on self-report and
calibrated with temperature scaling, a prior correction and a perceptually tuned ambiguous zone
agrees with listeners on gender where self-report and a third-party detector disagree more often
than either of them, and is indistinguishable from self-report elsewhere; on age against the
listeners it is at least as close as self-report (QWK \vGFourFpOldQwk{} for the fp32
checkpoint and \vGoldEightNewQwk{} for the production model, against \vTeightGoldSurveyQwk{} on
275 gold recordings; we do not claim a difference), within the limits set by the listeners' own disagreement. It runs in a 2-vCPU task
without a GPU and has answered the app's users since 2026-11-24. On gold the three age
distributions differ: self-report is the widest, the listeners compress voices into 25--44, and
the model is shifted up (90 of 275 voices in 45+, against 75 by self-report and 54 by the
listeners). On production traffic the model was also older than the survey of the same users
(0.500 against 0.409 in 45+), as on \texttt{eval\_self} (0.287 against 0.257), and the int8
encoder adds to this. A shift of the CORAL thresholds fitted to the survey distribution of
production traffic restored the 25--34 bucket on the test fold, on gold and on VoxCeleb. Live,
over \vLiveDays{} days, the 45+ gap for new users closed (\vLiveGap; Section~\ref{sec:shift}). On
public corpora the model transfers to read and broadcast speech, for gender (balanced accuracy
\vVoxGenUttBacc{} per utterance on VoxCeleb and \vCvAdultBal{} on adult Common Voice speakers) and
for age on VoxCeleb (exact \vVoxAgeIntNewSpkExact, QWK \vVoxIntNewSpkQwk). The next step is a
retrained model. It will balance languages in the sampler, against the under-prediction of 45+
for Russian speech, and add a perceptual target for age. Other open questions
are a larger and more diverse gold set grown from user feedback and a better treatment of voices
that listeners hear as ambiguous.

\section*{Acknowledgements}
We thank two colleagues at Vocal Image O\"U for rating the gold set.

\section*{Data and code availability}
The recordings are private user data of Vocal Image O\"U and are not released; neither are the
code and the model.

\providecommand{\doi}{}\renewcommand{\doi}[1]{doi:~\href{https://doi.org/#1}{\nolinkurl{#1}}}
\bibliographystyle{abbrvnat}
\bibliography{refs}

\end{document}